\pdfoutput=1
\documentclass[12pt]{article}
\usepackage{amsmath,amssymb,mathtools,bm}
\usepackage{booktabs,caption,cite}
\usepackage[hidelinks]{hyperref}
\hypersetup{
  pdftitle={Stress-tensor flows for Dirac--Born--Infeld theories},
  pdfauthor={Atsushi Sone, Ryosuke Suda, Kentaroh Yoshida},
  pdfkeywords={Dirac--Born--Infeld theory, non-linear electrodynamics, stress-tensor deformation, D-branes}
}
\numberwithin{equation}{section}

\global\arraycolsep=2pt
\newcommand{\dd}{\mathrm d}
\newcommand{\tr}{\operatorname{tr}}
\newcommand{\Lag}{\mathcal L}
\newcommand{\G}{\mathcal G}
\newcommand{\Id}{\mathbf 1}

\allowdisplaybreaks

\begin{document}
\setcounter{page}{0}
\thispagestyle{empty}
\vspace*{0.5cm}

\begin{flushright}
STUPP-26-313 ~~~~~~
\end{flushright}

\vspace*{0.3cm}

\begin{center}
{\Large\bfseries Stress-tensor flows for Dirac--Born--Infeld theories}
\vspace*{1.2cm}\\
{\large
Atsushi Sone$^{\ddagger}$\footnote{E-mail:~sone.a.239$\_$at$\_$ms.saitama-u.ac.jp},
Ryosuke Suda$^{\ddagger}$\footnote{E-mail:~r.suda.813$\_$at$\_$ms.saitama-u.ac.jp}
and Kentaroh Yoshida$^{\ddagger}$\footnote{E-mail:~kenyoshida$\_$at$\_$mail.saitama-u.ac.jp}}
\end{center}

\vspace*{0.2cm}

\begin{center}
{\itshape $^{\ddagger}$Graduate School of Science and Engineering, Saitama University,\\
255 Shimo-Okubo, Sakura-ku, Saitama 338-8570, Japan}
\end{center}

\vspace{0.5cm}

\begin{abstract}
We construct stress-tensor flows for abelian Dirac--Born--Infeld
theories. The flow is described by a single parameter,
and the seed theory consists of Maxwell theory and free
massless real scalar fields.
In four dimensions, we show that the flow equation can be
expressed solely in terms of the stress tensor for a single
scalar field, but that this is no longer possible for two or
more scalar fields. By incorporating the Noether currents
associated with constant shifts of the scalars, we obtain an
exact four-dimensional flow equation for an arbitrary number
of scalar fields. For six scalars, this gives the flow equation
for the bosonic Dirac--Born--Infeld action of a single D3-brane
in flat ten-dimensional spacetime.
We derive the current contribution directly in four dimensions
and show that it arises from the stress along the compact
directions upon dimensional reduction of ten-dimensional
Born--Infeld theory.
Finally, we extend the flow equation to arbitrary spacetime
dimensions and classify the cases in which the shift currents
can be eliminated, according to the spacetime dimension and
the number of scalar fields.
\end{abstract}
\setcounter{footnote}{0}
\newpage
\tableofcontents
\newpage

\section{Introduction}

Nonlinear electrodynamics (NLED) provides a broad framework for exploring
electromagnetic duality, causality, and wave propagation beyond Maxwell's theory
\cite{Sorokin2021}. Born--Infeld (BI) theory is a classic example
\cite{BornInfeld1934}, while in four dimensions ModMax realizes both conformal
and electromagnetic duality invariance \cite{Bandos2020}. Subsequent works have
constructed Born--Infeld-type extensions of ModMax and studied the conditions for the absence of birefringence
\cite{Ferko2023Duality,Ferko2023Birefringence}. 
A classification of theories
without birefringence was given in \cite{RussoTownsend2023}.

\medskip

In parallel, deformations generated by local composite operators built from the
stress tensor have been studied extensively. Their prototype is the
two-dimensional $T\overline{T}$ deformation, an irrelevant deformation that
retains substantial analytic control and, in favorable cases, preserves
integrability and grants access to finite-volume spectra
\cite{SmirnovZamolodchikov2016,Cavaglia:2016oda}. Although a quantum
$T\overline{T}$ operator is not generally well defined in higher dimensions,
constructing flow equations at the classical level remains significant: they
organize nonlinear effective actions, expose how duality and causality
constraints act on deformation trajectories, and
connect dimensional reduction with brane dynamics.
In particular, flow equations expressing $\partial_\lambda \Lag_\lambda$ in terms
of stress-tensor invariants have been found for BI theory, ModMax--BI theory, and
brane actions
\cite{Conti2018,Taylor2018,Babaei2022,Ferko2022,Conti2022,Ferko2023Duality,Brizio2026}.
In addition, the Courant--Hilbert representation yields exact flows for a class
of
one-scale
self-dual theories in four dimensions \cite{Pezhman2026}.

\medskip

For Dirac--Born--Infeld (DBI) theories containing both a gauge field and
worldvolume scalars, the flow structure is much more delicate because
stress-tensor invariants alone need not capture the coupled dynamics across all
dimensions and scalar counts. Exact coupled flows have been established mainly in
two and three dimensions \cite{Blair2025}, following separate analyses of the
gauge and scalar sectors in three dimensions
\cite{Ferko2024DBI}.
Even when arbitrary-dimensional BI flows are considered \cite{Brizio2026},
coupled multi-scalar DBI flows in higher dimensions remain largely unresolved.

\medskip

Indeed, while the stress tensor suffices to determine the three-dimensional DBI
flow for any number of scalars \cite{Blair2025,Brizio2026}, the situation in four
dimensions is far less clear. A prime example is the worldvolume theory of a
single D3-brane in flat ten-dimensional spacetime, which couples an abelian gauge
field to six real scalars representing transverse fluctuations. 
For this theory, (6.24) of \cite{Blair2025} gives $\partial_\lambda\Lag_\lambda$
through first order in the deformation parameter $\lambda$. Extending this
perturbative result to finite
$\lambda$ therefore raises the natural question of whether the stress tensor
alone still governs the flow once all six scalars are dynamical.

\medskip

In this paper, we construct an exact four-dimensional DBI flow equation for an
abelian gauge field coupled to an arbitrary number of real scalars, incorporating
both the stress tensor and the Noether currents associated with constant scalar
shifts. We derive the current contribution directly in four dimensions and show
that it corresponds to part of
the stress along compact directions of a higher-dimensional BI
theory. In particular, reducing the ten-dimensional BI flow on $T^6$ reproduces the flow for
the bosonic D3-brane DBI action.

\medskip

We also clarify when the shift currents can be eliminated.
At fixed $\lambda>0$, we require $\partial_\lambda\Lag_\lambda$ to be a
single-valued function of the invariants of the stress tensor throughout
the regular real branch. In particular, these invariants must determine any choice of root. 
In four dimensions, a single scalar allows the flow to be expressed solely in
terms of stress-tensor invariants---as anticipated in
\cite{Brizio2026}---with a separate expression
for null scalar gradients, whereas for two or more scalars we exhibit pairs of
configurations with identical stress tensors and Lagrangians but distinct values
of $\partial_\lambda\Lag_\lambda$. In five or more dimensions, by contrast, the
stress tensor alone fails to determine the flow even for a single scalar.

\medskip

The paper is organized as follows. Section~\ref{sec:dbi} analyzes the
four-dimensional theory with a single scalar, and Section~\ref{sec:multiscalar}
extends the discussion to multiple scalars, showing why the stress tensor alone
fails for $N\ge 2$ and deriving the flow with shift currents.
Section~\ref{sec:dim-reduction} relates this shift-current flow to dimensional
reduction and applies it to the D3-brane. Section~\ref{sec:classification}
generalizes to arbitrary spacetime dimensions, identifies when the stress tensor
suffices, and tabulates the allowed scalar counts. Finally,
Section~\ref{sec:discussion} summarizes our results and outlines open directions.

\section{Four-dimensional single-scalar DBI flow equation}
\label{sec:dbi}

In this section, we construct a flow equation
satisfied by the DBI Lagrangian

\subsection{Construction of the flow equation}

We work in four-dimensional spacetime with a metric $g_{\mu\nu}$ of signature $(-,+,+,+)$. We denote the scalar field by $\phi$ and the abelian gauge field by $A_\mu$. The field strength is defined by 
\begin{align}
 F_{\mu\nu} &= \partial_\mu A_\nu - \partial_\nu A_\mu \,.
 \label{eq:F-definition}
\end{align}

\medskip

The classical DBI action is given by
\begin{align}
 I_\lambda &= -\frac{1}{\lambda}\int \dd^4x\,\left( \sqrt{-\det\G_{\mu\nu}}
 -\sqrt{-\det g_{\mu\nu}}\right) \notag\\*
 &= \int \dd^4x\,\sqrt{-\det g_{\mu\nu}}\,\Lag_\lambda \,,
 \qquad
 \Lag_\lambda \equiv \frac{1-\mathcal K}{\lambda} \,,
 \label{eq:action}
\end{align}
where we have subtracted the $\sqrt{-\det g_{\mu\nu}}$
term so that the action vanishes for $F_{\mu\nu}=0$ and $\partial_\mu\phi=0$.
The DBI matrix $\G_{\mu\nu}$ and $\mathcal K$ are defined by
\begin{align}
 \G_{\mu\nu} &\equiv g_{\mu\nu} + \lambda\,\partial_\mu\phi\,\partial_\nu\phi + \sqrt{\lambda}\,F_{\mu\nu}
 \,, \qquad
 \mathcal K \equiv \sqrt{\frac{\det\G_{\mu\nu}}{\det g_{\mu\nu}}} 
 \, .
 \label{eq:dbi-matrix}
\end{align}
The branch of the square root is chosen so that $\mathcal K\to1$ in the limit $\lambda\to0$. In the canonical normalization, the parameter $\lambda$ has mass dimension $[\lambda]=-4$, and we assume $\lambda>0$ and $\mathcal K>0$.

\medskip

Here, let us consider the limit $\lambda\to0$. Note that changing the sign of
$\sqrt{\lambda}$ in~\eqref{eq:dbi-matrix}
interchanges $\G_{\mu\nu}$ and $\G_{\nu\mu}$
due to the antisymmetry of $F_{\mu\nu}$, leaving its determinant unchanged.
Hence, the expansion of $\mathcal K$ contains only integer powers of $\lambda$,
and the Lagrangian in~\eqref{eq:action} remains finite in this limit. Expanding
$\mathcal{L}_\lambda$ around $\lambda = 0$ gives
\begin{align}
 \Lag_\lambda &= -\frac14 F_{\mu\nu}F^{\mu\nu}
 -\frac12\partial_\mu\phi\,\partial^\mu\phi
 +\mathcal O(\lambda), 
\label{eq:seed}
\end{align}
whose leading part is Maxwell theory plus a free massless scalar field.
Equivalently, $\mathcal{L}_\lambda$ can be regarded as a deformed Lagrangian with
parameter $\lambda$
and this free theory as its seed. We now ask whether the DBI Lagrangian satisfies
a $T\bar{T}$-like flow equation involving only $\lambda$ and the stress tensor.

\medskip

For this purpose, we first evaluate the partial derivative of
$\Lag_\lambda$ in \eqref{eq:action} with respect to $\lambda$ at fixed
$g_{\mu\nu}$, $F_{\mu\nu}$ and $\partial_\mu\phi$\,, 
\begin{align}
 \frac{\partial\Lag_\lambda}{\partial\lambda}
 &=\frac{\mathcal K-1}{\lambda^2}-\frac{\mathcal K}{4\lambda^2}(\G^{-1})^{\nu\mu}
   \left(2\lambda\partial_\mu\phi\,\partial_\nu\phi
   +\sqrt{\lambda}F_{\mu\nu}\right) \notag\\*
 &=\frac{1}{4\lambda^2}\left[\mathcal K(\G^{-1})^{(\mu\nu)}g_{\mu\nu}-4
   -\lambda\mathcal K(\G^{-1})^{(\mu\nu)}
   \partial_\mu\phi\,\partial_\nu\phi\right] \,,
 \label{eq:dbi-derivative-contractions}
\end{align}
where the second equality follows from \eqref{eq:dbi-matrix} and
$(\G^{-1})^{\nu\mu}\G_{\mu\nu}=4$. To rewrite the right-hand side of
\eqref{eq:dbi-derivative-contractions}
in terms of the stress tensor, we use its definition 
\begin{align}
 T_{\mu\nu}
 &\equiv -\frac{2}{\sqrt{-\det g_{\rho\sigma}}}\frac{\delta I_\lambda}{\delta  g^{\mu\nu}}.
 \label{eq:stress-definition}
\end{align}
This energy-momentum tensor is explicitly computed as 
\begin{align}
 T^{\mu\nu}
 &=\frac1\lambda
 \left[g^{\mu\nu}-\mathcal K(\G^{-1})^{(\mu\nu)}\right],
 \qquad
 (\G^{-1})^{(\mu\nu)}
 \equiv \frac12\left[(\G^{-1})^{\mu\nu}+(\G^{-1})^{\nu\mu}\right].
 \label{eq:stress-dbi}
\end{align}

Rearranging \eqref{eq:stress-dbi} and contracting with $g_{\mu\nu}$, we obtain
\begin{align}
 \mathcal K(\G^{-1})^{(\mu\nu)}&=g^{\mu\nu}-\lambda T^{\mu\nu} \,,
 \qquad
 \mathcal K(\G^{-1})^{(\mu\nu)}g_{\mu\nu}=4-\lambda\tr T \,
 \label{eq:stress-contractions}
\end{align}
where $\tr T\equiv T^\mu{}_\mu=g_{\mu\nu}T^{\mu\nu}$.
Substituting these relations into \eqref{eq:dbi-derivative-contractions}, we obtain
\begin{align}
 \frac{\partial\Lag_\lambda}{\partial\lambda}
 &=-\frac{1}{4\lambda} (\tr T+C )  \,,
 \label{eq:dbi-flow-with-C}
\end{align}
where
\begin{align}
 C&\equiv(g^{\mu\nu}-\lambda T^{\mu\nu})\partial_\mu\phi\,\partial_\nu\phi \,.
 \label{eq:single-scalar-C}
\end{align}
For constant $\phi$, $C$ vanishes, and \eqref{eq:dbi-flow-with-C} reduces to the flow equation for BI electrodynamics,
\begin{align}
 \frac{\partial\Lag_\lambda}{\partial\lambda}
 &=- \frac{1}{4\lambda}\tr T \,.
\end{align}

\medskip

The remaining task is to express $C$ in \eqref{eq:single-scalar-C} solely in terms of $\lambda$ and scalar invariants of the stress tensor. One such invariant is the trace $\tr T$ appearing in \eqref{eq:dbi-flow-with-C}, but additional invariants are required here. To construct them systematically, we consider the characteristic polynomial of $T^\mu{}_\nu$,
\begin{align}
 \det(z\delta^\mu{}_\nu-T^\mu{}_\nu)
 &=z^4-e_1(T)\,z^3+e_2(T)\,z^2-e_3(T)\,z+e_4(T) \,,
 \label{eq:elementary-definition}
\end{align}
where $e_k(T)$ are the elementary symmetric polynomials in the eigenvalues of
$T^\mu{}_\nu$.
Traces of products are taken with one index raised. For instance,
$\tr(T^2)=T^\mu{}_\nu T^\nu{}_\mu$.
Explicitly,
\begin{align}
 e_1(T)&=\tr T \,, \notag\\*
 e_2(T)&=\frac12\left[(\tr T)^2-\tr(T^2)\right] \,, \notag\\*
 e_3(T)&=\frac16\left[(\tr T)^3-3\tr T\,\tr(T^2)+2\tr(T^3)\right] \,, \notag\\*
 e_4(T)&=\det T^\mu{}_\nu \,.
 \label{eq:e2e3-explicit}
\end{align}

\medskip

The scalar gradient enters both the DBI matrix
\eqref{eq:dbi-matrix} and the contraction $C$ in
\eqref{eq:single-scalar-C} through the symmetric tensor
\begin{align}
 X_{\mu\nu}&\equiv\partial_\mu\phi\,\partial_\nu\phi \,,
 \qquad
 X^\mu{}_\nu\equiv g^{\mu\rho}X_{\rho\nu} \,.
 \label{eq:X-tensor}
\end{align}
In terms of this tensor, we have
\begin{align}
 \tr X&\equiv X^\mu{}_\mu
 =\partial_\mu\phi\,\partial^\mu\phi \,,
 \qquad
 C=\tr X-\lambda\tr(TX) \,.
 \label{eq:X-definition}
\end{align}

\medskip

To eliminate the explicit dependence on the scalar gradient
from \eqref{eq:dbi-flow-with-C}, we use the following two
identities derived in Appendix~\ref{app:characteristic},
\begin{align}
 (\tr X)(\tr T+C)
 &=2\lambda\left[2\lambda\det T^\mu{}_\nu-e_3(T)\right] \,,
 \label{eq:XC-identity}\\
 \tr X
 &=-\tr T+\lambda e_2(T)-\lambda^2e_3(T)
   +\lambda^3\det T^\mu{}_\nu \,.
 \label{eq:X-identity}
\end{align}
For $\tr X\neq0$, substituting \eqref{eq:XC-identity}
into \eqref{eq:dbi-flow-with-C} and then using
\eqref{eq:X-identity}, we obtain the desired flow equation,
\begin{align}
 \frac{\partial\Lag_\lambda}{\partial\lambda}
 &=-\frac{2\lambda\det T^\mu{}_\nu-e_3(T)}
 {2\tr X} \notag\\
 &=\frac{2\lambda\det T^\mu{}_\nu-e_3(T)}
 {2\left[\tr T-\lambda e_2(T)+\lambda^2e_3(T)
 -\lambda^3\det T^\mu{}_\nu\right]} \,.
 \label{eq:main-flow}
\end{align}
Note that the derivation of \eqref{eq:main-flow} involves
division by $\tr X$. We therefore treat the case
$\tr X=0$ separately in the next subsection.

\subsection{Null scalar gradients}
\label{sec:null}

For $\tr X=0$, both the numerator and the denominator
in \eqref{eq:main-flow} vanish by \eqref{eq:XC-identity}
and \eqref{eq:X-identity}.
To determine $C$ in this case, we use another identity
derived in Appendix~\ref{app:characteristic},
\begin{align}
 C^2
 &=(\tr T)^2-4e_2(T)
 +\frac{4}{\lambda}(\tr T+\tr X) \,.
 \label{eq:C-square-identity}
\end{align}
Setting $\tr X=0$ reduces \eqref{eq:C-square-identity} to
\begin{align}
 C^2
 &=(\tr T)^2-4e_2(T)+\frac{4}{\lambda}\tr T \,.
 \label{eq:null-C-square}
\end{align}
Then, it is necessary to fix the sign of $C$.

\medskip 

Let $v_\mu=\partial_\mu\phi$ and $w_\mu=F_{\mu\nu}v^\nu$. As shown in Appendix~\ref{app:null-gradient}, at $\tr X=0$ we have 
\begin{align}
 C&=-\frac{\lambda}{\mathcal K}w_\mu w^\mu \,.
 \label{eq:null-C-fields}
\end{align}
By the antisymmetry of $F_{\mu\nu}$, we have $v^\mu w_\mu=0$. Since a vector orthogonal to a nonzero null vector is either spacelike or null, it follows that $w_\mu w^\mu\geq0$, which also holds trivially when $v_\mu=0$. Hence, on the branch with $\lambda>0$ and $\mathcal K>0$, we obtain $C\leq0$.

\medskip 

Solving \eqref{eq:null-C-square} with this sign choice gives
\begin{align}
 C&=-\sqrt{
 (\tr T)^2-4e_2(T)+\frac{4}{\lambda}\tr T
 } \,.
 \label{eq:null-C}
\end{align}
Substituting \eqref{eq:null-C} into \eqref{eq:dbi-flow-with-C} yields the flow equation
\begin{align}
 \frac{\partial\Lag_\lambda}{\partial\lambda}
 &=\frac{1}{4\lambda}
 \left[
 -\tr T+
 \sqrt{
 (\tr T)^2-4e_2(T)+\frac{4}{\lambda}\tr T
 }
 \right] \,.
 \label{eq:null-T}
\end{align}
Using \eqref{eq:X-identity}, the condition $\tr X=0$ is reformulated in terms of $\lambda$ and the stress-tensor invariants, so no explicit profile of $\phi$ is needed to branch between \eqref{eq:main-flow} and \eqref{eq:null-T}. In this sense, the flow of four-dimensional DBI theory with a single real scalar field closes on $\lambda$ and the stress-tensor invariants across all causal types of $\partial_\mu\phi$.

\medskip

Having shown that the DBI Lagrangian satisfies
\eqref{eq:main-flow} and \eqref{eq:null-T}, we may ask
whether it is uniquely determined by the free initial
condition at $\lambda=0$.
For a discussion of perturbative uniqueness,
see Appendix~\ref{app:uniqueness-stress}.

\section{Four-dimensional multi-scalar DBI flow equations}
\label{sec:multiscalar}

In the previous section, we considered the single-scalar case because an obstruction arises in the multi-scalar generalization. In this section, we first explain this obstruction and then present its resolution, which is to introduce the conserved currents associated with the scalar-field shift symmetries.

\subsection[An obstruction to a flow depending only on the stress tensor]{An obstruction to a flow depending only on the stress tensor}

Let $\phi^I$ ($I=1,2,\ldots,N$) denote $N$ real scalar fields. To generalize the DBI action \eqref{eq:action} of the previous section, we set
\begin{align}
 X_{\mu\nu}&\equiv\sum_{I=1}^N\partial_\mu\phi^I\partial_\nu\phi^I \,,
 \qquad
 \G_{\mu\nu}\equiv g_{\mu\nu}+\lambda X_{\mu\nu}+\sqrt{\lambda}F_{\mu\nu} \,.
 \label{eq:multiscalar-dbi-matrix}
\end{align}
The Lagrangian is again given by \eqref{eq:action}, and as $\lambda\to0$ it reduces to Maxwell theory coupled to $N$ free massless scalar fields. Because the metric variation does not depend on the number of scalars, the stress tensor retains the form \eqref{eq:stress-dbi}. By analogy with \eqref{eq:dbi-flow-with-C}, we obtain
\begin{align}
 \frac{\partial\Lag_\lambda}{\partial\lambda}
 &=-\frac{1}{4\lambda}(\tr T+C) \,,
 \qquad
 C\equiv(g^{\mu\nu}-\lambda T^{\mu\nu})
 X_{\mu\nu} \,,
 \label{eq:multiscalar-flow-identity}
\end{align}
where $C$ is the multi-scalar generalization of \eqref{eq:single-scalar-C}.

\medskip 

For a single scalar, $X^\mu{}_\nu$ has rank at most one and satisfies
$X^\mu{}_\rho X^\rho{}_\nu=(\tr X)X^\mu{}_\nu$.
The derivation in Appendix~\ref{app:characteristic} uses this rank
bound to express $C$ in terms of stress-tensor invariants.
For $N\geq2$, the rank can exceed one.
We now show that the stress tensor alone need not determine $C$.
By \eqref{eq:multiscalar-flow-identity}, it suffices to find two
field configurations with the same stress tensor but different
values of $\partial\Lag_\lambda/\partial\lambda$ at a fixed
$\lambda>0$.

\medskip

For this purpose, we work in four-dimensional Minkowski spacetime
with Cartesian coordinates $(t,x,y,z)$ and write
$F=\tfrac12 F_{\mu\nu}\,\dd x^\mu\wedge\dd x^\nu$.
We measure the coupling in units of a fixed $\lambda_0>0$
and the field strengths and scalar gradients in units of
$\lambda_0^{-1/2}$.
For $N=2$, consider the following two field configurations.
\begin{align}
 A:\qquad &F_A=\sqrt{2}\,\dd x\wedge\dd y \,,
 \notag\\
 &\dd\phi_A^1=\frac{\sqrt{5}}{2}(\dd t+\dd x) \,,
 \qquad
 \dd\phi_A^2=\dd z \,,
 \notag\\[4pt]
 B:\qquad &F_B=\frac{\sqrt{6}}{2}(\dd t+\dd x)\wedge\dd y
 +\frac{1}{2}(\dd t+3\dd x)\wedge\dd z \,,
 \notag\\
 &\dd\phi_B^1=\frac{1}{2}(\dd t-\dd x) \,,
 \qquad
 \dd\phi_B^2=\dd y \,.
 \label{eq:two-fields}
\end{align}
Evaluating the determinant factors gives
\begin{align}
 \mathcal K_A^2
 &=1+\lambda(1-\lambda)
 \left(3+\frac{5}{2}\lambda\right),
 \qquad
 \mathcal K_B^2
 =1+\lambda(1-\lambda)(3+\lambda),
\end{align}
so both configurations stay on the regular real branch with $\mathcal K>0$ for all $0\leq\lambda\leq1$. At $\lambda=1$, direct evaluation yields
\begin{align}
 T_{\mu\nu}^{(A)}&=T_{\mu\nu}^{(B)},
 \qquad
 \Lag_1^{(A)}=\Lag_1^{(B)}=0,
 \qquad
 \left.
 \frac{\partial\Lag_\lambda^{(A)}}{\partial\lambda}
 \right|_{\lambda=1}
 =\frac{11}{4},
 \qquad
 \left.
 \frac{\partial\Lag_\lambda^{(B)}}{\partial\lambda}
 \right|_{\lambda=1}
 =2.
 \label{eq:multiscalar-counterexample}
\end{align}
Thus, the two configurations have the same stress tensor
and the same Lagrangian but different values of
$\partial_\lambda\Lag_\lambda$.
Taking $\phi^3,\ldots,\phi^N$ to be constant extends this
counterexample to any $N>2$.
Hence, for $N\geq2$, even the stress tensor and the
Lagrangian together do not determine the flow.

\subsection{Including scalar shift currents}

In the previous subsection, we showed that the stress tensor alone cannot determine the flow when two or more scalar fields are present. Here we construct a flow equation by incorporating the Noether currents associated with the constant shift symmetries of the scalars.

\medskip

Because the DBI action \eqref{eq:action} depends on $\phi^I$ only through their derivatives $\partial_\mu\phi^I$, it is invariant under constant shifts
\begin{align}
 \phi^I&\to\phi^I+c^I \,.
\end{align}
Differentiating $\Lag_\lambda$ with respect to the scalar gradients gives the corresponding Noether currents 
\begin{align}
 J_I^\mu
 &\equiv
 \frac{\partial\Lag_\lambda}{\partial(\partial_\mu\phi^I)}
 =-\Pi^{\mu\nu}\partial_\nu\phi^I \,,
 \qquad
 \Pi^{\mu\nu}\equiv g^{\mu\nu}-\lambda T^{\mu\nu} \,,
 \label{eq:shift-current}
\end{align}
and the scalar equations of motion imply $\nabla_\mu J_I^\mu=0$.

\medskip

To show that $\Pi^{\mu\nu}$ is invertible on the branch under consideration, we introduce the symmetric tensor
\begin{align}
 h_{\mu\nu}
 &\equiv g_{\mu\nu}
 +\lambda X_{\mu\nu} \,.
 \label{eq:induced-metric}
\end{align}
Since $h_{\mu\nu}=\G_{(\mu\nu)}$, we obtain from \eqref{eq:stress-dbi}
\begin{align}
 \Pi^{\mu\nu}
 &=\mathcal K(\G^{-1})^{\mu\rho}h_{\rho\sigma}
  (\G^{-1})^{\nu\sigma} \,.
 \label{eq:pi-factorization}
\end{align}
It therefore suffices to establish the invertibility of $h_{\mu\nu}$.

\medskip

Suppose that $h_{\mu\nu}$ is singular. In a local Lorentz frame its spatial block
is positive definite by \eqref{eq:induced-metric}, so $h_{\mu\nu}$ must be
positive semidefinite. Adding a real antisymmetric tensor to a positive definite
symmetric tensor preserves the sign of the determinant, since a nonzero real
vector in the kernel would contradict positive definiteness. By continuity,
$\det(h_{\mu\nu}+\sqrt{\lambda}F_{\mu\nu})\geq0$ for positive semidefinite
$h_{\mu\nu}$. This contradicts $\det\G_{\mu\nu}=\mathcal K^2\det g_{\mu\nu}<0$.
Thus $h_{\mu\nu}$ and $\Pi^{\mu\nu}$ are invertible. The argument applies in any
dimension $d\geq2$.

\medskip

Using
$(\Pi^{-1})_{\mu\nu}$, we rewrite $C$ in
\eqref{eq:multiscalar-flow-identity} as
\begin{align}
 C&=\Pi^{\mu\nu}X_{\mu\nu}
 =\sum_{I=1}^N
 \Pi^{\mu\nu}\partial_\mu\phi^I\partial_\nu\phi^I
 =\sum_{I=1}^N
 J_I^\mu(\Pi^{-1})_{\mu\nu}J_I^\nu \,.
 \label{eq:multiscalar-current}
\end{align}
Substituting \eqref{eq:multiscalar-current} into \eqref{eq:multiscalar-flow-identity}, the flow equation for four-dimensional DBI theory with $N$ real scalars takes the form
\begin{align}
 \frac{\partial\Lag_\lambda}{\partial\lambda}
 &=-\frac{1}{4\lambda}
 \left(
 \tr T+
 \sum_{I=1}^N J_I^\mu(\Pi^{-1})_{\mu\nu}J_I^\nu
 \right) \,.
 \label{eq:4d-multi-flow}
\end{align}
In Appendix~\ref{app:uniqueness-current}, we show that
the DBI Lagrangian is the unique perturbative solution of
\eqref{eq:4d-multi-flow} with Maxwell theory and $N$ free
massless scalars as the initial condition at $\lambda=0$.
Here we assume that $\lambda$ is the only dimensionful
parameter and that the Lagrangian reduces to the BI
Lagrangian for constant scalars.
As we will see in Section~\ref{sec:dim-reduction}, the shift-current contribution admits a geometric interpretation in terms of the stress tensor along the compact directions of a higher-dimensional BI theory.

\section{Dimensional reduction of Born--Infeld flows}
\label{sec:dim-reduction}

In the previous section, we derived the multi-scalar flow equation; here we corroborate it from dimensional reduction. In particular, reducing ten-dimensional BI theory on six compact directions recovers the six-scalar flow equation relevant to the bosonic DBI action of a single D3-brane.

\subsection{Higher-dimensional Born--Infeld theory}

We start from BI theory in $D$ dimensions. Let $\widehat g_{MN}$ be the $D$-dimensional metric and $\widehat A_M$ an abelian gauge field with field strength
\begin{align}
 \widehat F_{MN}
 &=\partial_M\widehat A_N-\partial_N\widehat A_M \,.
\end{align}
The corresponding BI action is
\begin{align}
 \widehat I_{\widehat\lambda}
 &=\int\dd^Dx\,
 \sqrt{-\det\widehat g_{MN}}\,
 \widehat\Lag_{\widehat\lambda} \,,
 \qquad
 \widehat\Lag_{\widehat\lambda}
 \equiv\frac{1-\widehat{\mathcal K}}{\widehat\lambda} \,,
 \label{eq:higher-bi-action}
\end{align}
with deformation parameter $\widehat\lambda$ and
\begin{align}
 \widehat\G_{MN}
 &\equiv\widehat g_{MN}
 +\sqrt{\widehat\lambda}\,\widehat F_{MN} \,,
 \qquad
 \widehat{\mathcal K}
 \equiv\sqrt{\frac{\det\widehat\G_{MN}}{\det\widehat g_{MN}}} \,.
 \label{eq:higher-bi-matrix}
\end{align}

By the same metric variation as in \eqref{eq:stress-dbi}, the stress tensor takes the form
\begin{align}
 \widehat T^{MN}
 &=\frac{1}{\widehat\lambda}
 \left[
 \widehat g^{MN}
 -\widehat{\mathcal K}(\widehat\G^{-1})^{(MN)}
 \right] \,.
 \label{eq:higher-bi-stress}
\end{align}
Differentiating $\widehat\Lag_{\widehat\lambda}$ in \eqref{eq:higher-bi-action} with respect to $\widehat\lambda$ and substituting \eqref{eq:higher-bi-stress} yields the parent flow equation
\begin{align}
 \frac{\partial\widehat\Lag_{\widehat\lambda}}{\partial\widehat\lambda}
 &=\frac{1}{4\widehat\lambda}
 \left(
 (D-4)\,\widehat\Lag_{\widehat\lambda}-\tr\widehat T
 \right) \,,
 \label{eq:parent-flow}
\end{align}
where $\tr\widehat T=\widehat T^M{}_M=\widehat g_{MN}\widehat T^{MN}$. This agrees with (4.5) and (4.6) of
\cite{Brizio2026}. In the next subsection, we specialize to $D=4+N$ on
$\mathcal{M}_4\times T^N$, perform the dimensional reduction, and relate the
internal components of $\widehat T^{MN}$ to the scalar shift currents in four
dimensions.

\subsection{The higher-dimensional origin of the shift-current term}

For the reduction from four to three dimensions, the contribution of the compact direction to the trace was discussed in (5.32b) and (5.33) of \cite{Brizio2026}.
Let us now set $D=4+N$ and dimensionally reduce the BI theory on a spacetime of
the form $\mathcal{M}_4\times T^N$, where $T^N$ is a flat $N$-torus. We denote
the four-dimensional coordinates by $x^\mu$ ($\mu=0,1,2,3$) and the torus
coordinates by $y^I$ ($I=1,\ldots,N$). We take the metric to be
\begin{align}
 \widehat g_{MN}
 &=\begin{pmatrix}
 g_{\mu\nu}(x)&0\\
 0&\delta_{IJ}
 \end{pmatrix}
\end{align}
and restrict the gauge field $\widehat A_M$ to be independent of $y^I$. The components of the field strength are then
\begin{align}
 \widehat F_{\mu\nu}
 &=\partial_\mu\widehat A_\nu-\partial_\nu\widehat A_\mu \,,
 \qquad
 \widehat F_{\mu I}=\partial_\mu\widehat A_I \,,
 \qquad
 \widehat F_{IJ}=0 \,,
\end{align}
so the internal components $\widehat A_I$ yield $N$ scalar fields in four dimensions. Let $V_N=\int_{T^N}\dd^Ny$ denote the volume of the torus. To obtain canonically normalized kinetic terms as $\widehat\lambda\to0$, we define the four-dimensional fields by
\begin{align}
 A_\mu&=\sqrt{V_N}\,\widehat A_\mu \,,
 \qquad
 \phi^I=\sqrt{V_N}\,\widehat A_I \,.
 \label{eq:volume-normalization}
\end{align} 
In terms of \eqref{eq:volume-normalization}, we have
\begin{align}
 \sqrt{\widehat\lambda}\,\widehat F_{\mu\nu}
 &=\sqrt{\frac{\widehat\lambda}{V_N}}\,F_{\mu\nu} \,,
 \qquad
 \sqrt{\widehat\lambda}\,\widehat F_{\mu I}
 =\sqrt{\frac{\widehat\lambda}{V_N}}\,\partial_\mu\phi^I \,.
 \label{eq:rescaled-field-strength}
\end{align}
It is therefore convenient to define the four-dimensional deformation parameter as follows:
\begin{align}
 \lambda&\equiv\frac{\widehat\lambda}{V_N} \,.
 \label{eq:reduced-lambda}
\end{align}
The higher-dimensional BI matrix then takes the form
\begin{align}
 \widehat\G_{MN}
 &=\begin{pmatrix}
 g_{\mu\nu}+\sqrt{\lambda}\,F_{\mu\nu}
 &\sqrt{\lambda}\,\partial_\mu\phi^J\\
 -\sqrt{\lambda}\,\partial_\nu\phi^I
 &\delta_{IJ}
 \end{pmatrix} \,.
 \label{eq:multiscalar-block}
\end{align}

\medskip

Evaluating the determinant of \eqref{eq:multiscalar-block} gives
\begin{align}
 \det\widehat\G_{MN}
 &=\det\left(
 g_{\mu\nu}+\sqrt{\lambda}\,F_{\mu\nu}
 +\lambda\sum_{I=1}^N
 \partial_\mu\phi^I\partial_\nu\phi^I
 \right)
 =\det\G_{\mu\nu} \,,
 \label{eq:reduced-determinant}
\end{align}
where we have used the definitions of $X_{\mu\nu}$ and $\G_{\mu\nu}$ in \eqref{eq:multiscalar-dbi-matrix}. Since
$\det\widehat g_{MN}=\det g_{\mu\nu}$,
we have $\widehat{\mathcal K}=\mathcal K$ and hence
\begin{align}
 V_N\widehat\Lag_{\widehat\lambda}&=\Lag_\lambda \,.
 \label{eq:reduced-lagrangian}
\end{align}
Integrating over the torus, therefore, reproduces the four-dimensional DBI action, $\widehat I_{\widehat\lambda}=I_\lambda$.

\medskip

Since $\widehat g_{\mu I}=0$, only the diagonal blocks of the inverse of
$\widehat\G_{MN}$ in \eqref{eq:multiscalar-block} contribute to $\tr\widehat T$. They are
\begin{align}
 (\widehat\G^{-1})^{\mu\nu}
 &=(\G^{-1})^{\mu\nu} \,, \notag\\
 (\widehat\G^{-1})^{IJ}
 &=\delta^{IJ}
 -\lambda\,\partial_\mu\phi^I
 (\G^{-1})^{\mu\nu}\partial_\nu\phi^J \,.
 \label{eq:inverse-blocks}
\end{align}
Substituting \eqref{eq:inverse-blocks} into \eqref{eq:higher-bi-stress} yields
\begin{align}
 V_N\widehat T^{\mu\nu}
 &=T^{\mu\nu} \,,
 \label{eq:external-stress}\\
 V_N\widehat T^{IJ}
 &=\Lag_\lambda\delta^{IJ}
 +(g^{\mu\nu}-\lambda T^{\mu\nu})
 \partial_\mu\phi^I\partial_\nu\phi^J \notag\\*
 &=\Lag_\lambda\delta^{IJ}
 -J_I^\mu\partial_\mu\phi^J \,,
 \label{eq:internal-stress}
\end{align}
where we used \eqref{eq:stress-dbi} and \eqref{eq:shift-current}. Taking the trace and using \eqref{eq:multiscalar-flow-identity}, we find
\begin{align}
 V_N\tr\widehat T
 &=\tr T+N\Lag_\lambda
 -\sum_{I=1}^N J_I^\mu\partial_\mu\phi^I \notag\\
 &=\tr T+N\Lag_\lambda+C \,.
 \label{eq:reduced-trace}
\end{align}

\medskip

We can now dimensionally reduce \eqref{eq:parent-flow}. At fixed torus volume $V_N$, \eqref{eq:reduced-lambda} and \eqref{eq:reduced-lagrangian} give
\begin{align}
 \frac{\partial\Lag_\lambda}{\partial\lambda}
 &=V_N^2\frac{\partial\widehat\Lag_{\widehat\lambda}}{\partial\widehat\lambda} \,.
 \label{eq:reduced-lambda-derivative}
\end{align}
Using \eqref{eq:reduced-trace} together with $D=4+N$ in \eqref{eq:parent-flow} then yields
\begin{align}
 \frac{\partial\Lag_\lambda}{\partial\lambda}
 &=\frac{1}{4\lambda}\left(N\Lag_\lambda-V_N\tr\widehat T\right) \notag\\
 &=-\frac{1}{4\lambda}\left(\tr T+C\right) \,.
 \label{eq:reduced-multi}
\end{align}
The term $N\Lag_\lambda$ cancels against the corresponding term in the internal trace, and we recover \eqref{eq:multiscalar-flow-identity}. The remaining contribution $C$ from the compact directions is precisely the shift-current term in \eqref{eq:4d-multi-flow}.
For constant scalars, $\widehat F_{\mu I}=0$ and
\eqref{eq:reduced-determinant} yields the four-dimensional BI Lagrangian,
as required by the boundary condition in Appendix~\ref{app:uniqueness-current}.

\medskip

For $N=1$, which corresponds to reducing five-dimensional BI theory on a circle, \eqref{eq:internal-stress} simplifies to
\begin{align}
 V_1\widehat T^y{}_y&=\Lag_\lambda+C \,.
\end{align}
Eliminating $C$ as in Section~\ref{sec:dbi} then reproduces \eqref{eq:main-flow} for $\tr X\neq0$ and \eqref{eq:null-T} for $\tr X=0$.

\subsection{The D3-brane flow}
\label{sec:d3}

We now apply the preceding results to a single D3-brane
in the probe approximation.
As a simple on-shell background of type IIB supergravity,
we take ten-dimensional Minkowski spacetime with a constant
dilaton and vanishing background form fields.
In static gauge, the six transverse coordinates give rise
to six worldvolume scalar fields.

\medskip

Setting the fermions to zero, the local DBI Lagrangian agrees,
up to the constant tension term, with that obtained by reducing
ten-dimensional abelian BI theory on $T^6$ and setting
$g_{\mu\nu}=\eta_{\mu\nu}$
\cite{Tseytlin1999,Bergshoeff2013}.
In our normalization, we subtract the constant brane tension
so that the Lagrangian vanishes at
$F_{\mu\nu}=\partial_\mu\phi^I=0$.
The resulting Lagrangian is
\begin{align}
 \Lag_\lambda
 &=\frac{1}{\lambda}
 \left[
 1-\sqrt{
 -\det\left(\eta_{\mu\nu}+\sqrt{\lambda}F_{\mu\nu}
 +\lambda X_{\mu\nu}\right)
 }
 \right] \,,
 \qquad
 X_{\mu\nu}=
 \sum_{I=1}^6\partial_\mu\phi^I\partial_\nu\phi^I \,.
 \label{eq:d3-lagrangian}
\end{align}
In the free limit $\lambda\to0$, this reduces to Maxwell
theory coupled to six massless real scalars.

\medskip

The stress tensor is obtained by setting
$g_{\mu\nu}=\eta_{\mu\nu}$ after the metric variation
in \eqref{eq:stress-definition}.
Setting $N=6$ in \eqref{eq:reduced-multi} and using
\eqref{eq:multiscalar-current}, we obtain the D3-brane
flow equation at fixed $F_{\mu\nu}$ and $\partial_\mu\phi^I$,
\begin{align}
 \frac{\partial\Lag_\lambda}{\partial\lambda}
 &=-\frac{1}{4\lambda}
 \left(
 \tr T+
 \sum_{I=1}^6 J_I^\mu(\Pi^{-1})_{\mu\nu}J_I^\nu
 \right) \,,
 \qquad
 \Pi^{\mu\nu}=\eta^{\mu\nu}-\lambda T^{\mu\nu} \,.
 \label{eq:d3-brane-flow}
\end{align}
Here $J_I^\mu$ are the Noether currents associated with
the constant shift symmetries of $\phi^I$, and
\eqref{eq:d3-brane-flow} holds exactly at finite $\lambda$.
Under the assumptions of Appendix~\ref{app:uniqueness},
the D3-brane Lagrangian \eqref{eq:d3-lagrangian} is the
unique perturbative solution of \eqref{eq:d3-brane-flow}.

\medskip

To compare with the perturbative D3-brane flow of \cite{Blair2025}, we expand
\eqref{eq:d3-lagrangian} at fixed $F_{\mu\nu}$ and $\partial_\mu\phi^I$. The
traces below use $X^\mu{}_\nu$ and $F^\mu{}_\nu$. We find
\begin{align}
 \left.\frac{\partial\Lag_\lambda}{\partial\lambda}
 \right|_{\lambda=0}
 &=\frac14\tr(X^2)-\frac12\tr(XF^2)+\frac18\tr(F^4)
 -\frac18\left[\tr X-\frac12\tr(F^2)\right]^2 \,.
 \label{eq:d3-leading}
\end{align}
The free-theory stress tensor is
\begin{align}
 (T_0)^\mu{}_\nu
 &=X^\mu{}_\nu-F^\mu{}_\rho F^\rho{}_\nu+\Lag_0\delta^\mu{}_\nu \,,
 \qquad
 \Lag_0=-\frac12\tr X+\frac14\tr(F^2) \,,
\end{align}
which allows us to rewrite \eqref{eq:d3-leading} as
\begin{align}
 \left.\frac{\partial\Lag_\lambda}{\partial\lambda}
 \right|_{\lambda=0}
 &=\frac14\tr(T_0^2)-\frac18(\tr T_0)^2
 -\frac18\tr(F^4)+\frac1{32}[\tr(F^2)]^2 \,.
\end{align}
This agrees with the zeroth-order term in (6.25) of \cite{Blair2025} for $p=3$, upon identifying $t=\lambda$ and dividing the Lagrangian density in that reference by $\sqrt{-\det g_{\mu\nu}}$. 

\medskip

Finally, this ten-dimensional viewpoint also clarifies the counterexample of Section~\ref{sec:multiscalar}. Holding $\phi^3,\ldots,\phi^6$ constant embeds the two configurations in \eqref{eq:two-fields} into the D3-brane theory. At $\lambda=1$, their external stress tensors coincide and $\Lag_1=0$ for both, whereas their internal traces multiplied by $V_6$ are $-9/2$ and $-3/2$, respectively. The ten-dimensional trace therefore separates the two values of the $\lambda$-derivative in \eqref{eq:multiscalar-counterexample}, confirming that the internal stress components carry the missing flow information.

\section{The DBI flow equations across dimensions}
\label{sec:classification}

While the preceding section also made contact with higher-dimensional BI theory via reduction, our main flow-equation analysis has focused on four dimensions. Here we generalize to arbitrary spacetime dimensions and ask how many scalars admit a flow equation built solely from the stress tensor. We show that including the scalar shift currents suffices in all dimensions and summarize the permitted scalar counts for the stress tensor alone in a table.

\subsection{General flow equations}

In Section~\ref{sec:multiscalar},
we constructed the flow equation \eqref{eq:4d-multi-flow} for four-dimensional
DBI theories with an arbitrary number of scalar fields. We now generalize this
result to arbitrary spacetime dimensions $d\geq2$.
We use the same DBI matrix \eqref{eq:multiscalar-dbi-matrix} and Lagrangian
\eqref{eq:action}. In canonical normalization, $[\lambda]=-d$ and
$[F_{\mu\nu}]=[\partial_\mu\phi^I]=d/2$. At fixed metric and fields, the
derivative
with respect to $\lambda$ becomes
\begin{align}
 \frac{\partial\Lag_\lambda}{\partial\lambda}
 &=-\frac{1}{4\lambda^2}
 \left[
 4+(d-4)\mathcal K
 -\mathcal K(\G^{-1})^{(\mu\nu)}g_{\mu\nu}
 +\lambda\mathcal K(\G^{-1})^{(\mu\nu)}
 X_{\mu\nu}
 \right].
 \label{eq:general-flow-derivative}
\end{align}
The term proportional to $d-4$ is absent in
\eqref{eq:dbi-derivative-contractions}.
Equation~\eqref{eq:general-flow-derivative} is equivalent to (5.4) of
\cite{Brizio2026} for a flat target-space metric $\delta_{IJ}$. The Lagrangian
density in that reference corresponds to $\sqrt{-\det g_{\mu\nu}}\,\Lag_\lambda$
in our conventions.
The stress tensor is still given by
\eqref{eq:stress-dbi}, from which we obtain
\begin{align}
 \mathcal K(\G^{-1})^{(\mu\nu)}
 &=g^{\mu\nu}-\lambda T^{\mu\nu},
 \qquad
 \mathcal K(\G^{-1})^{(\mu\nu)}g_{\mu\nu}
 =d-\lambda\tr T.
\end{align}
Substituting these expressions into
\eqref{eq:general-flow-derivative}, we obtain
\begin{align}
 \frac{\partial\Lag_\lambda}{\partial\lambda}
 &=-\frac{1}{4\lambda}
 \left[(4-d)\Lag_\lambda+\tr T+C\right].
 \label{eq:multiscalar-general-flow}
\end{align}
Here $C$ is defined in \eqref{eq:multiscalar-flow-identity}
and can be expressed in terms of the Noether currents
associated with the scalar shift symmetries, as shown
in \eqref{eq:multiscalar-current}.
Thus, whether the flow equation
\eqref{eq:multiscalar-general-flow} can be expressed
solely in terms of the stress tensor reduces to whether
the combination $(4-d)\Lag_\lambda+C$ can be expressed
solely in terms of the stress tensor.
Here we require the flow to be a single-valued function
of the stress-tensor invariants on the entire regular
real branch at fixed $\lambda>0$, allowing arbitrary
functions, including nonpolynomial ones.

\medskip 

If we include the shift currents, \eqref{eq:multiscalar-current} determines $C$ for any $d$.
For $d\ne4$, we also need $\Lag_\lambda$ in \eqref{eq:multiscalar-general-flow}.
Inverting \eqref{eq:shift-current}, which holds in any dimension, gives $\partial_\mu\phi^I=-(\Pi^{-1})_{\mu\nu}J_I^\nu$.
Thus the stress tensor and the shift currents also determine $h_{\mu\nu}$ in \eqref{eq:induced-metric}.
Taking the determinant of \eqref{eq:pi-factorization} and using
$\Pi^{\mu\rho}g_{\rho\nu}=\delta^\mu{}_\nu-\lambda T^\mu{}_\nu$,
we find
\begin{align}
 \det(\delta^\mu{}_\nu-\lambda T^\mu{}_\nu)
 &=\mathcal K^{d-4}\frac{\det h_{\mu\nu}}{\det g_{\mu\nu}} \,.
 \label{eq:det-general}
\end{align}
For $d\ne4$, this fixes the positive value of $\mathcal K$ and
hence $\Lag_\lambda=(1-\mathcal K)/\lambda$.
Thus the stress tensor and the shift currents determine the DBI
flow in every dimension $d\geq2$.
In Appendix~\ref{app:uniqueness-current} we prove perturbative uniqueness
for \eqref{eq:multiscalar-general-flow} with $\Lag_\lambda$ kept explicit,
since \eqref{eq:det-general} need not hold for a general Lagrangian.

\medskip

For pure BI theory ($N=0$), we have
$C=0$ and $h_{\mu\nu}=g_{\mu\nu}$.
Using \eqref{eq:det-general} to eliminate $\Lag_\lambda$ for $d\ne4$,
we obtain
\begin{align}
 \frac{\partial\Lag_\lambda}{\partial\lambda}
 &=-\frac{\tr T}{4\lambda}
 +\begin{cases}
 \displaystyle
 \frac{d-4}{4\lambda^2}
 \left[
 1-\{\det(\delta^\mu{}_\nu-\lambda T^\mu{}_\nu)\}^{1/(d-4)}
 \right]
 & (d\neq4),
 \\[6pt]
 0 & (d=4).
 \end{cases}
 \label{eq:bi-flow}
\end{align}
This reproduces (4.9) and (4.21) of \cite{Brizio2026}. 
Thus, for pure BI theory, a flow equation built solely
from the stress tensor can be constructed in arbitrary
spacetime dimensions $d\geq2$.

\subsection{Flows in three and two dimensions}
\label{sec:low-d}

For the remaining cases, we first reproduce the flow
equations obtained in \cite{Blair2025,Brizio2026}
for $d=2,3$ from the general expression
\eqref{eq:multiscalar-general-flow}.
We then provide explicit counterexamples for cases
in which the flow equation cannot be constructed
solely from the stress tensor.

\medskip 

In general, since $h_{\mu\nu}$ defined in
\eqref{eq:induced-metric} is symmetric and
$F_{\mu\nu}$ is antisymmetric, we have
\begin{align}
 \det(h_{\mu\nu}+sF_{\mu\nu})
 &=\det(h_{\mu\nu}-sF_{\mu\nu})
\end{align}
for any real $s$.
Thus, $\det(h_{\mu\nu}+sF_{\mu\nu})$ is an even
polynomial in $s$ of degree at most $d$.
In particular, for $d=2,3$, it is at most quadratic
in $s$.
Since its values at $s=0$ and $s=\sqrt{\lambda}$
are
$\det h_{\mu\nu}$ and $\det\G_{\mu\nu}$,
respectively, we can write
\begin{align}
 \det(h_{\mu\nu}+sF_{\mu\nu})
 &=\det h_{\mu\nu}+\frac{s^2}{\lambda}(\det\G_{\mu\nu}-\det h_{\mu\nu}).
\end{align}
Differentiating
with respect to $s$ at fixed $h_{\mu\nu}$, $F_{\mu\nu}$ and $\lambda$, and
setting $s=\sqrt{\lambda}$, we obtain
\begin{align}
 (\G^{-1})^{(\mu\nu)}h_{\mu\nu}
 &=d-2+2\frac{\det h_{\mu\nu}}{\det\G_{\mu\nu}}.
 \label{eq:low-d-identity}
\end{align}
Contracting \eqref{eq:stress-dbi} with $h_{\mu\nu}$ and using
\eqref{eq:multiscalar-flow-identity}, we find
\begin{align}
 \mathcal K(\G^{-1})^{(\mu\nu)}h_{\mu\nu}
 &=d-\lambda\tr T+\lambda C \,.
 \label{eq:low-d-trace}
\end{align}
Combining \eqref{eq:low-d-identity} and \eqref{eq:low-d-trace} with
\eqref{eq:det-general} and $\det\G_{\mu\nu}=\mathcal K^2\det g_{\mu\nu}$
gives
\begin{align}
 d-\lambda\tr T+\lambda C
 &=(d-2)\mathcal K
 +2\mathcal K^{3-d}
 \det(\delta^\mu{}_\nu-\lambda T^\mu{}_\nu).
\end{align}
Using this relation in \eqref{eq:multiscalar-general-flow},
we obtain the flow equation for $d=2,3$:
\begin{align}
 \frac{\partial\Lag_\lambda}{\partial\lambda}
 &=-\frac{\tr T}{2\lambda}
 +\frac{1}{2\lambda^2}
 \left[
 d-2+(3-d)\mathcal K
 -\mathcal K^{3-d}
 \det(\delta^\mu{}_\nu-\lambda T^\mu{}_\nu)
 \right].
 \label{eq:low-d-flow}
\end{align}
The dependence on $\mathcal K$ cancels for $d=3$.
For $d=2$, one factor of $\mathcal K$ remains.
In the following, we examine these two cases separately.

\subsubsection*{The $d=3$ case}

Setting $d=3$ in \eqref{eq:low-d-flow}
and expanding the determinant, we obtain
\begin{align}
 \frac{\partial\Lag_\lambda}{\partial\lambda}
 &=-\frac{1}{2\lambda}
 \left(\tr T-\frac{1}{\lambda}\right)
 -\frac{1}{2\lambda^2}
 \det(\delta^\mu{}_\nu-\lambda T^\mu{}_\nu)
 \\
 &=\frac{1}{4}
 \left[\tr(T^2)-(\tr T)^2\right]
 +\frac{\lambda}{2}\det T^\mu{}_\nu.
 \label{eq:d3-flow}
\end{align}
The first and second lines reproduce (5.26) of
\cite{Brizio2026} and (6.29b) of \cite{Blair2025},
respectively. Thus, in three dimensions, a flow equation built solely
from the stress tensor can be constructed for an
arbitrary number of scalar fields.

\subsubsection*{The $d=2$ case}

On the other hand, setting $d=2$ in \eqref{eq:low-d-flow}
gives
\begin{align}
 \frac{\partial\Lag_\lambda}{\partial\lambda}
 &=-\frac{\tr T}{2\lambda}
 +\frac{\mathcal K}{2\lambda^2}
 \left[
 1-\det(\delta^\mu{}_\nu-\lambda T^\mu{}_\nu)
 \right],
 \label{eq:d2-flow-eq1}
\end{align}
in which $\mathcal K$ remains.
In two dimensions,
$\det\G_{\mu\nu}=\det h_{\mu\nu}+\lambda\det F_{\mu\nu}$. It follows from
\eqref{eq:det-general} that
\begin{align}
 \det(\delta^\mu{}_\nu-\lambda T^\mu{}_\nu)
 &=1-\frac{\lambda}{\mathcal K^2}
 \det F^\mu{}_\nu.
\end{align}
Expanding the determinant on the left-hand side gives
\begin{align}
 -\tr T+\lambda\det T^\mu{}_\nu
 &=-\frac{1}{\mathcal K^2}\det F^\mu{}_\nu.
\end{align}
Therefore, on the branch under consideration
with $\mathcal K>0$, the flow equation
\eqref{eq:d2-flow-eq1} can be written as
\begin{align}
 \frac{\partial\Lag_\lambda}{\partial\lambda}
 &=-\frac{\tr T}{2\lambda}
 -\frac{1}{2\lambda\sqrt{\lambda}}
 \sqrt{-\det F^\mu{}_\nu}
 \sqrt{\det(\delta^\mu{}_\nu-\lambda T^\mu{}_\nu)-1}
 \\
 &=-\frac{1}{2\lambda}
 \left[
 \tr T
 +\sqrt{-\det F^\mu{}_\nu}
 \sqrt{-\tr T+\lambda\det T^\mu{}_\nu}
 \right].
\end{align}
The first and second lines reproduce (5.15) of
\cite{Brizio2026} and (6.29a) of \cite{Blair2025},
respectively.
In both expressions, $F_{\mu\nu}$ appears explicitly.

\medskip 

For
$N=1$, the two roots of the quadratic equation (5.19) of \cite{Brizio2026}
correspond to the two signs in (5.21) of that reference. The choice
depends on whether the scalar gradient $\partial_\mu\phi$ is spacelike or
timelike.
It remains to determine whether the stress tensor alone fixes this choice.
In the next subsection, we show by an explicit counterexample
that the stress tensor alone cannot determine the flow
even for $N=1$.

\subsection{Obstructions across dimensions}

We now identify the values of $d$ and $N$ for which
the flow cannot be expressed solely in terms of $\lambda$
and the stress tensor.
As in Section~\ref{sec:multiscalar}, we construct field
configurations with identical stress tensors but different
values of $\partial_\lambda\Lag_\lambda$ at the same
value of $\lambda$.

\medskip

Let $\lambda_0>0$ be arbitrary.
Since the field strength and scalar gradients enter the DBI
matrix through $\sqrt{\lambda}F_{\mu\nu}$ and
$\sqrt{\lambda}\,\partial_\mu\phi^I$, respectively,
we measure $\lambda$ in units of $\lambda_0$ and
$F_{\mu\nu}$ and $\partial_\mu\phi^I$ in units of
$\lambda_0^{-1/2}$.
In these units, we construct the counterexamples at
$\lambda=1$.
Restoring the units multiplies $T_{\mu\nu}$ and
$\partial_\lambda\Lag_\lambda$ by $\lambda_0^{-1}$
and $\lambda_0^{-2}$, respectively.
Thus the counterexamples hold for any $\lambda_0>0$.

\subsubsection*{Two dimensions ($d=2$, $N\geq1$)}

First, for $N=2$, consider the one-parameter family of field configurations in two-dimensional Minkowski spacetime,
\begin{align}
 \dd\phi^1&=\sqrt{1-u}\,\dd x^0 \,,
 \qquad
 \dd\phi^2=\sqrt{2u-1}\,\dd x^1 \,,
 \qquad
 F_{01}=u \,,
 \qquad
 \frac12\leq u\leq1 \,.
\end{align}
Substituting these fields into the DBI matrix gives
\begin{align}
 \mathcal K^2
 &=1-\lambda(1-u)(2-u)
 -\lambda^2(1-u)(2u-1) \,.
\end{align}
Since $\mathcal K^2\geq u^2>0$ for $0\leq\lambda\leq1$, these configurations stay on the branch under consideration. At $\lambda=1$, we find
\begin{align}
 T^\mu{}_\nu&=\mathrm{diag}(-1,0) \,,
 \qquad
 \left.
 \frac{\partial\Lag_\lambda}{\partial\lambda}
 \right|_{\lambda=1}
 =\frac{1-u}{2} \,,
\end{align}
so $\partial_\lambda\Lag_\lambda$ varies continuously while the stress tensor remains fixed. Holding the remaining scalars constant as in Section~\ref{sec:multiscalar} immediately extends these counterexamples to $N>2$. Thus, for any $N\geq2$, no flow equation can be constructed solely from the stress tensor.

\medskip

The endpoints $u=1/2$ and $u=1$ further yield a counterexample for $N=1$, where
$\dd\phi^2=0$ and $\dd\phi^1=0$, respectively. Relabeling the nontrivial scalar
in each case as $\phi$, the two configurations share the same stress tensor,
whereas $\partial_\lambda\Lag_\lambda|_{\lambda=1}$ equals $1/4$ for $u=1/2$ and
$0$ for $u=1$.
For this stress tensor, (5.19) of \cite{Brizio2026} reduces to
$2\mathcal K^2-3\mathcal K+1=0$ at $\lambda=1$. Since $\mathcal K=u$ at this
point, the two endpoints realize both positive roots.
Moreover, the scalar gradient is timelike in the former configuration and
spacelike in the latter, so the square-root sign discussed in the previous
subsection cannot be fixed by the stress tensor alone. Consequently, a
stress-tensor-only flow equation is ruled out even for $N=1$.

\subsubsection*{Multiple scalars in higher dimensions ($d\geq4$, $N\geq2$)}

The four-dimensional counterexample of Section~\ref{sec:multiscalar} extends readily to $d>4$.
We embed the two configurations in
$\mathbb R^{1,3}\times\mathbb R^{d-4}$ by setting all components of $F$ and
$\dd\phi^I$ along the additional spatial directions to zero.
In Cartesian coordinates, the DBI matrix $\G_{\mu\nu}$ and the mixed stress
tensor $T^\mu{}_\nu$ take the block-diagonal forms
\begin{align}
 \G^{(d)}&=\G^{(4)}\oplus\Id_{d-4} \,, \notag\\*
 T^{(d)}&=T^{(4)}\oplus\Lag_\lambda^{(d)}\Id_{d-4} \,.
 \label{eq:stress-embedding}
\end{align}
In these units each four-dimensional configuration and its extension have the
same dimensionless functions of $\lambda/\lambda_0$, namely $\mathcal K$ and
$\lambda_0\Lag_\lambda$.
Moreover, because the two configurations in Section~\ref{sec:multiscalar} share
identical stress tensors and Lagrangians at $\lambda=1$, their $d$-dimensional
stress tensors coincide as well. Since their values of
$\partial_\lambda\Lag^{(4)}_\lambda|_{\lambda=1}$ differ, however, the
corresponding derivatives $\partial_\lambda\Lag^{(d)}_\lambda|_{\lambda=1}$ also
differ. Therefore, for $d\geq4$ and $N\geq2$, even the stress tensor together
with the Lagrangian fails to determine the flow.

\subsubsection*{A single scalar in higher dimensions ($d\geq5$, $N=1$)}

Finally, we show that for $d\geq5$, no flow equation can be constructed solely from the stress tensor even in the single-scalar theory. In $d$-dimensional Minkowski spacetime, define
\begin{align}
 k&=\left\lfloor\frac{d-3}{2}\right\rfloor \,,
 \qquad
 t=2^{k+1} \,,
 \qquad
 j=2k+2 \,,
 \qquad
 c=
 \begin{cases}
  2 & (d=2k+3) \,,\\
  1 & (d=2k+4) \,,
 \end{cases}
\end{align}
and consider the two field configurations
\begin{align}
 A:\quad
 \dd\phi_A
 &=E_A q_A\,\dd x^0-b_A p_A\,\dd x^1 \,,
 \notag\\
 F_A
 &=(E_A p_A\,\dd x^0+b_A q_A\,\dd x^1)
 \wedge\dd x^j
 +\sum_{r=1}^{k}\dd x^{2r}\wedge\dd x^{2r+1} \,,
 \\
 B:\quad
 \dd\phi_B
 &=-b_B p_B\,\dd x^1-E_B q_B\,\dd x^{d-1} \,,
 \notag\\
 F_B
 &=-\dd x^0\wedge
 (b_B q_B\,\dd x^1+E_B p_B\,\dd x^{d-1}) \,.
\end{align}
Here the parameters are given by
\begin{align}
 E_A&=\sqrt{1-\frac{2}{t}} \,,
 &
 b_A&=\sqrt{3} \,,
 &
 p_A&=\sqrt{\frac{2c-1}{2t-1}} \,,
 &
 q_A&=\sqrt{1-p_A^2} \,,
 \\
 E_B&=\frac{1}{\sqrt{2}} \,,
 &
 b_B&=1 \,,
 &
 p_B&=\sqrt{\frac{2t-1}{3}} \,,
 &
 q_B&=\sqrt{p_B^2-1} \,.
\end{align}
Substituting these fields into the DBI matrix gives
\begin{align}
 \mathcal K_A^2
 &=\left[1-\left(1-\frac{2}{t}\right)\lambda\right]
 (1+3\lambda)(1+\lambda)^k \,,
 \\
 \mathcal K_B^2
 &=\left(1-\frac{\lambda}{2}\right)(1+\lambda) \,.
\end{align}
Both expressions are positive throughout
$0\leq\lambda\leq1$, so these configurations lie on the branch under
consideration. At $\lambda=1$, we obtain
the same index orders, the corresponding blocks of
$\delta^\mu{}_\nu-\lambda T^\mu{}_\nu$ are $\mathrm{diag}(t,1/2,c)$ and
$\mathrm{diag}(1/2,2,t)$. Each additional magnetic block of A contributes the
identity to this tensor. In odd dimensions $j=d-1$ and $c=2$. In even dimensions
$c=1$ and the unused direction $d-1$ contributes $2$. Thus in both cases we find
\begin{align}
 T^{(A)\mu}{}_\nu
 &=T^{(B)\mu}{}_\nu
 =\mathrm{diag}
 \left(
  1-t,\frac12,
  \underbrace{0,\ldots,0}_{d-3},-1
 \right) \,,
\end{align}
whereas
\begin{align}
 \left.
 \frac{\partial\Lag^{(A)}_\lambda}{\partial\lambda}
 \right|_{\lambda=1}
 &=\frac{t-k}{2}-\frac34 \,,
 \qquad
 \left.
 \frac{\partial\Lag^{(B)}_\lambda}{\partial\lambda}
 \right|_{\lambda=1}
 =\frac14 \,.
\end{align}
Since $k\geq1$ for $d\geq5$, the difference between these values satisfies
\begin{align}
 \left.
 \frac{\partial\Lag^{(A)}_\lambda}{\partial\lambda}
 \right|_{\lambda=1}
 -
 \left.
 \frac{\partial\Lag^{(B)}_\lambda}{\partial\lambda}
 \right|_{\lambda=1}
 &=\frac{2^{k+1}-k-2}{2}>0 \,.
\end{align}
Thus, for $d\geq5$ and $N=1$, a stress-tensor-only flow equation is excluded. Unlike the multi-scalar counterexample above, however, the two configurations here have different Lagrangians, so this counterexample does not rule out a flow equation involving both the stress tensor and $\Lag_\lambda$.

\subsection{Summary of results}

Based on the above results, we summarize in Table~\ref{tab:classification} whether a flow equation for DBI theories can be constructed solely from the stress tensor, depending on the spacetime dimension $d$ and the number of scalar fields $N$.

\begin{table}[htbp]
 \centering
 \setlength{\tabcolsep}{10pt}
 \renewcommand{\arraystretch}{1.1}
 \begin{tabular}{lcccc}
  \toprule
  $N \setminus d$ & $d=2$ & $d=3$ & $d=4$ & $d\geq5$ \\
  \midrule
  $N=0$    & \eqref{eq:bi-flow} & \eqref{eq:bi-flow}
           & \eqref{eq:bi-flow} & \eqref{eq:bi-flow} \\
  $N=1$    & \textemdash & \eqref{eq:d3-flow}
           & \eqref{eq:main-flow}, \eqref{eq:null-T} & \textemdash \\
  $N\geq2$ & \textemdash & \eqref{eq:d3-flow}
           & \textemdash & \textemdash \\
  \bottomrule
 \end{tabular}
\caption[DBI flow equations in terms of stress-tensor invariants.]{%
 DBI flow equations in terms of stress-tensor invariants.
 A dash indicates that, at fixed $\lambda>0$, two field configurations on the
 regular real branch can have identical stress tensors but different values
 of $\partial_\lambda\Lag_\lambda$.}
 \label{tab:classification}
\end{table}

In particular, a flow equation built solely from
the stress tensor can be constructed for pure BI
theory in arbitrary spacetime dimensions
\eqref{eq:bi-flow} and for three-dimensional DBI
theories with an arbitrary number of scalar fields
\eqref{eq:d3-flow}.
In other spacetime dimensions, however, such a flow
equation can be constructed for theories containing
scalar fields only in the case $d=4$, $N=1$,
as given by \eqref{eq:main-flow} and
\eqref{eq:null-T}.
Unlike in the two-dimensional single-scalar case,
which of these two expressions applies can be
determined solely from the stress-tensor invariants
through \eqref{eq:X-identity}.
These restrictions apply only when the flow equation is required to be expressed
solely in terms of the stress tensor. If the
scalar shift currents are also available, \eqref{eq:multiscalar-general-flow} and
\eqref{eq:det-general} determine the flow for every
$d\geq2$ and $N\geq0$.

\section{Summary and discussion}
\label{sec:discussion}

We have constructed the four-dimensional DBI flow for an abelian gauge field coupled to an arbitrary number of real scalars. The flow depends on the shift currents through a single quadratic contraction with $(\Pi^{-1})_{\mu\nu}$, where $\Pi^{\mu\nu}=g^{\mu\nu}-\lambda T^{\mu\nu}$. For the six transverse scalars of a D3-brane, \eqref{eq:d3-brane-flow} yields the flow at finite deformation. Its higher-dimensional origin is the response of ten-dimensional BI theory to a variation of the internal metric. Once the volume contribution cancels, the internal trace reproduces precisely the term required in the four-dimensional flow equation \eqref{eq:4d-multi-flow}.

\medskip

With one scalar, the four-dimensional stress tensor determines this contraction,
even for a null gradient. With two or more scalars, however, configurations exist
whose stress tensors and Lagrangians agree while the shift currents lead to
different values of $\partial_\lambda\Lag_\lambda$. The role of the currents
therefore depends on both the scalar count and the spacetime dimension: in three
dimensions they can be eliminated for any number of scalars, in two dimensions
even the sign in the single-scalar expression carries independent information,
and in five or more dimensions a single scalar already obstructs a global
stress-tensor-only representation.
In all dimensions, it is sufficient to employ the stress tensor and the shift currents together,
since \eqref{eq:det-general} also determines the Lagrangian whenever it enters
\eqref{eq:multiscalar-general-flow} with a nonzero coefficient.

\medskip

We have established these identities along the classical DBI
family. Conversely, we may ask whether the flow equations
uniquely determine the DBI Lagrangian starting from the free
theory at $\lambda=0$.
For a single scalar in four dimensions, we show in
Appendix~\ref{app:uniqueness-stress} that
\eqref{eq:main-flow} and \eqref{eq:null-T} together
uniquely determine the DBI Lagrangian order by order
in $\lambda$ from the free initial condition alone.
For the flow equation \eqref{eq:multiscalar-general-flow}
with shift currents, we establish perturbative uniqueness
for any number of scalars in any dimension $d\geq2$,
provided that the Lagrangian reduces to the BI Lagrangian
for constant scalars and that $\lambda$ is the only
dimensionful parameter (see Appendix~\ref{app:uniqueness-current}).
\medskip

The uniqueness of the solution to a given flow equation
does not imply the uniqueness of the deformation operator.
For a single scalar in four dimensions, we can square the expression
for $(\tr X)C$ obtained from \eqref{eq:XC-identity} and use
\eqref{eq:C-square-identity} and \eqref{eq:X-identity} to eliminate
$C^2$ and $\tr X$, respectively. This gives an algebraic relation
among the four stress-tensor invariants. Adding a multiple of the
difference between the two sides of this relation to the deformation
operator leaves the flow unchanged along the DBI family.

\medskip

A natural next step is to understand how the
internal stress and transverse-translation currents combine with fermionic
degrees of freedom in a supersymmetric D3-brane flow. More broadly, incorporating
global-symmetry currents alongside the stress tensor offers a promising framework
for charting the space of exact flow equations beyond pure BI theory.

\section*{Acknowledgments}
The work of K.~Y.~was supported in part by JSPS KAKENHI Grant
Nos.~JP22H05115 and 25K07313, the Asahipen Hikari Foundation,
and the Daiwa Anglo-Japanese Foundation.

\appendix

\section*{Appendix}

\section{Stress-tensor identities for a single scalar field}
\label{app:matrix-identities}
In this appendix, we derive the identities used in Section~\ref{sec:dbi}
to eliminate $C$ from the flow equation \eqref{eq:dbi-flow-with-C}.
Appendix~\ref{app:characteristic} establishes the three identities
\eqref{eq:XC-identity}, \eqref{eq:X-identity} and \eqref{eq:C-square-identity},
\begin{align*}
 (\tr X)(\tr T+C)
 &=2\lambda\left[2\lambda\det T^\mu{}_\nu-e_3(T)\right] \,,\\
 \tr X
 &=-\tr T+\lambda e_2(T)-\lambda^2e_3(T)
   +\lambda^3\det T^\mu{}_\nu \,,\\
 C^2
 &=(\tr T)^2-4e_2(T)+\frac{4}{\lambda}(\tr T+\tr X) \,.
\end{align*}
For $\tr X\ne0$, the first two identities determine $\tr T+C$.
For $\tr X=0$, the third identity determines $C^2$.
To fix the sign of $C$ in this case, we derive
\eqref{eq:null-C-fields} in Appendix~\ref{app:null-gradient}.

\subsection{Derivation of the stress-tensor identities}
\label{app:characteristic}

We first derive \eqref{eq:X-identity}, since $\tr X$ also enters
the other two identities. Write $v_\mu=\partial_\mu\phi$, so that
$X_{\mu\nu}=v_\mu v_\nu$ and $h_{\mu\nu}=g_{\mu\nu}+\lambda v_\mu v_\nu$.
For a single scalar, we can evaluate $\det h_{\mu\nu}$ using the
matrix determinant lemma
\begin{align}
 \det(A+u w^{\mathsf T})
 &=(1+w^{\mathsf T}A^{-1}u)\det A \,,
 \label{eq:matrix-determinant-lemma}
\end{align}
where $A$ is invertible and $u,w$ are column vectors.
In four dimensions, \eqref{eq:det-general} then gives
\begin{align}
 \det(\delta^\mu{}_\nu-\lambda T^\mu{}_\nu)
 &=\frac{\det h_{\mu\nu}}{\det g_{\mu\nu}}
 =1+\lambda\tr X \,.
 \label{eq:E4}
\end{align}
Expanding the determinant on the left using
\eqref{eq:elementary-definition}, we find
\begin{align}
 1-\lambda\tr T+\lambda^2 e_2(T)-\lambda^3 e_3(T)
 +\lambda^4\det T^\mu{}_\nu&=1+\lambda\tr X \,.
 \label{eq:app-expanded-determinant}
\end{align}
Solving for $\tr X$ gives \eqref{eq:X-identity}.

\medskip

Consider the mixed tensor
$\Pi^\mu{}_\nu\equiv\Pi^{\mu\rho}g_{\rho\nu}
=\delta^\mu{}_\nu-\lambda T^\mu{}_\nu$.
Its trace is $4-\lambda\tr T$ and its determinant is given by
\eqref{eq:E4}. To obtain the remaining two elementary symmetric
polynomials $e_2(\Pi)$ and $e_3(\Pi)$, we compute
$\tr(\Pi^2)$ and $\tr(\Pi^{-1})$, where $\Pi^{-1}$ denotes the
inverse of $\Pi^\mu{}_\nu$. To relate these traces to $C=\tr(\Pi X)$,
we contract $\Pi^{\mu\rho}$ with $h_{\rho\nu}$ instead of $g_{\rho\nu}$.
This gives
\begin{align}
 H^\mu{}_\nu&\equiv\Pi^{\mu\rho}h_{\rho\nu}
 =\bigl[\Pi(\Id+\lambda X)\bigr]^\mu{}_\nu \,,
 \qquad
 \tr H=\tr\Pi+\lambda C \,.
 \label{eq:app-h-contraction}
\end{align}
Here and below, products and traces are taken with one index raised.
In four dimensions, the antisymmetry of $F_{\mu\nu}$ leads to a
quadratic identity for $H^\mu{}_\nu$ from which both traces follow.

\medskip

As shown after \eqref{eq:pi-factorization}, $h_{\mu\nu}$ is
invertible on the branch under consideration. We set
$Y^\mu{}_\nu\equiv\sqrt{\lambda}\,(h^{-1})^{\mu\rho}F_{\rho\nu}$.
Using $\G_{\mu\nu}=h_{\mu\nu}+\sqrt{\lambda}F_{\mu\nu}$ in
\eqref{eq:stress-dbi}, we obtain
\begin{align}
 H&=\frac{\mathcal K}{2}
 \left[(\Id+Y)^{-1}+(\Id-Y)^{-1}\right]
 =\mathcal K(\Id-Y^2)^{-1} \,.
 \label{eq:symmetric-inverse-app}
\end{align}
By transposition, $\det(z h_{\mu\nu}-\sqrt{\lambda}F_{\mu\nu})$
is even in $z$. Thus the characteristic polynomial of $Y^\mu{}_\nu$
is
\begin{align}
 \det(z\delta^\mu{}_\nu-Y^\mu{}_\nu)
 &=z^4-\frac12\tr(Y^2)z^2+\det Y^\mu{}_\nu \,.
 \label{eq:app-Y-characteristic}
\end{align}
By the Cayley--Hamilton theorem,
$Y^4=\tfrac12\tr(Y^2)Y^2-(\det Y^\mu{}_\nu)\Id$.
We can thus evaluate the inverse in \eqref{eq:symmetric-inverse-app}
using
\begin{align}
 (\Id-Y^2)\left[\left(1-\frac12\tr(Y^2)\right)\Id+Y^2\right]
 &=\det(\delta^\mu{}_\nu+Y^\mu{}_\nu)\,\Id \,.
\end{align}
Since
$\det(\delta^\mu{}_\nu+Y^\mu{}_\nu)
=\det\G_{\mu\nu}/\det h_{\mu\nu}
=\mathcal K^2/(1+\lambda\tr X)$ by \eqref{eq:E4},
we can rewrite \eqref{eq:symmetric-inverse-app} as
\begin{align}
 H&=\frac{1+\lambda\tr X}{\mathcal K}
 \left[\left(1-\frac12\tr(Y^2)\right)\Id+Y^2\right] \,.
\end{align}
Combining this expression with $H^{-1}=(\Id-Y^2)/\mathcal K$
cancels the terms proportional to $Y^2$ and gives
\begin{align}
 H+(1+\lambda\tr X)H^{-1}
 &=\frac{1+\lambda\tr X}{\mathcal K}
 \left(2-\frac12\tr(Y^2)\right)\Id
 =\frac{\tr H}{2}\Id \,.
 \label{eq:app-H-identity}
\end{align}

\medskip

We first compute $\tr(\Pi^2)$. For a single scalar,
$X_{\mu\nu}=v_\mu v_\nu$ implies $X^2=(\tr X)X$ and $X\Pi X=CX$.
In particular,
$(1+\lambda\tr X)(\Id+\lambda X)^{-1}
=(1+\lambda\tr X)\Id-\lambda X$.
Multiplying \eqref{eq:app-H-identity} on the right by $\Pi$
and using \eqref{eq:app-h-contraction}, we obtain
\begin{align}
 \Pi^2+\lambda\Pi X\Pi
 &=\frac{\tr\Pi+\lambda C}{2}\Pi
  -(1+\lambda\tr X)\Id+\lambda X \,.
 \label{eq:app-pi-square}
\end{align}
To cancel the term $\tr(\Pi^2 X)$, we multiply
\eqref{eq:app-pi-square} by $\Id-\lambda X$ before taking the trace.
Since $\tr(\Pi X\Pi X)=C^2$, this gives
\begin{align}
 \tr(\Pi^2)-\lambda^2 C^2
 &=\frac{(\tr\Pi)^2-\lambda^2 C^2}{2}-4-2\lambda\tr X \,.
 \label{eq:app-trace-pi-square}
\end{align}
It follows that
\begin{align}
 e_2(\Pi)&=\frac12\left[(\tr\Pi)^2-\tr(\Pi^2)\right]
 =\frac{(\tr\Pi)^2-\lambda^2 C^2}{4}+2+\lambda\tr X \,.
 \label{eq:app-pi-e2}
\end{align}

\medskip

In four dimensions, $e_3(\Pi)=(\det\Pi^\mu{}_\nu)\tr(\Pi^{-1})$.
Since $(\Id+\lambda X)H^{-1}=\Pi^{-1}$, we multiply
\eqref{eq:app-H-identity} on the left by $\Id+\lambda X$
and take the trace. Using \eqref{eq:E4} and $X^2=(\tr X)X$, we find
\begin{align}
 e_3(\Pi)
 &=\frac{\tr H}{2}(4+\lambda\tr X)
   -\tr\Pi-\lambda(2+\lambda\tr X)C \notag\\
 &=\tr\Pi+\frac{\lambda}{2}(\tr X)(\tr\Pi-\lambda C) \,.
 \label{eq:app-pi-e3}
\end{align}

\medskip

We now express these results in terms of the stress tensor.
Since $\Pi^\mu{}_\nu=\delta^\mu{}_\nu-\lambda T^\mu{}_\nu$,
\eqref{eq:elementary-definition} gives
\begin{align}
 e_2(\Pi)&=6-3\lambda\tr T+\lambda^2 e_2(T) \,,
 \label{eq:app-shift-e2}\\
 e_3(\Pi)&=4-3\lambda\tr T+2\lambda^2 e_2(T)-\lambda^3 e_3(T) \,.
 \label{eq:app-shift-e3}
\end{align}
Comparing \eqref{eq:app-shift-e2} and \eqref{eq:app-shift-e3}
with \eqref{eq:app-pi-e2} and \eqref{eq:app-pi-e3} determines
$e_2(T)$ and $e_3(T)$ in turn. Equation~\eqref{eq:X-identity}
then fixes $\det T^\mu{}_\nu$. We obtain
\begin{align}
 e_2(T)&=\frac{(\tr T)^2-C^2}{4}+\frac{\tr T+\tr X}{\lambda} \,,
 \label{eq:app-e2}\\
 e_3(T)&=\frac{(\tr T+C)(\tr T-C+\tr X)}{2\lambda} \,,
 \label{eq:app-e3}\\
 \det T^\mu{}_\nu&=\frac{(\tr T+C)(\tr T-C+2\tr X)}{4\lambda^2} \,.
 \label{eq:app-det}
\end{align}

\medskip

Multiplying \eqref{eq:app-det} by $2\lambda$ and subtracting
\eqref{eq:app-e3} cancels the common term proportional to
$(\tr T+C)(\tr T-C)$, leaving
\begin{align}
 2\lambda\det T^\mu{}_\nu-e_3(T)
 &=\frac{(\tr X)(\tr T+C)}{2\lambda} \,.
\end{align}

This proves \eqref{eq:XC-identity} without dividing by $\tr X$.
Finally, solving \eqref{eq:app-e2} for $C^2$ gives
\eqref{eq:C-square-identity}, which determines the magnitude of $C$
even when $\tr X=0$.

\subsection{The scalar contraction for a null gradient}
\label{app:null-gradient}

We now derive \eqref{eq:null-C-fields},
\begin{align*}
    C&=-\frac{\lambda}{\mathcal K}w_\mu w^\mu \,.
\end{align*}
From \eqref{eq:stress-dbi} and \eqref{eq:single-scalar-C}, we have
$C=\mathcal K\,v_\mu(\G^{-1})^{\mu\nu}v_\nu$.
Applying the matrix determinant lemma \eqref{eq:matrix-determinant-lemma} to
$g_{\mu\nu}+\sqrt{\lambda}F_{\mu\nu}=\G_{\mu\nu}-\lambda v_\mu v_\nu$,
we obtain
\begin{align}
 \lambda\mathcal K C
 &=\frac{\det\G_{\mu\nu}
 -\det(g_{\mu\nu}+\sqrt{\lambda}F_{\mu\nu})}{\det g_{\mu\nu}} \,.
 \label{eq:app-null-det}
\end{align}
At most one column in the expansion of $\det\G_{\mu\nu}$ can
come from $\lambda v_\mu v_\nu$, since any two such columns are
proportional. Its degree in $\sqrt{\lambda}$ is thus at most five.
Both determinants in the numerator of \eqref{eq:app-null-det}
are even in $\sqrt{\lambda}$ by transposition, so their degrees
are at most four. Their constant terms cancel.
Thus $\mathcal K C$ is at most linear in $\lambda$.

\medskip 

It therefore suffices to evaluate $\mathcal K C$ to first order
in $\lambda$. Expanding the inverse of $\G_{\mu\nu}$ gives
\begin{align}
 (\G^{-1})^{\mu\nu}
 &=g^{\mu\nu}-\sqrt{\lambda}F^{\mu\nu}
 +\lambda\bigl(F^\mu{}_\rho F^{\rho\nu}-v^\mu v^\nu\bigr)
 +\mathcal O(\lambda^{3/2}) \,.
 \label{eq:app-null-inverse-expansion}
\end{align}

Odd powers of $\sqrt{\lambda}$ drop out upon contraction with
$v_\mu v_\nu$, since reversing the sign of $\sqrt{\lambda}$
interchanges $\G_{\mu\nu}$ and $\G_{\nu\mu}$.
Writing $w_\mu=F_{\mu\nu}v^\nu$ and using $v^\mu F_{\mu\nu}=-w_\nu$,
we obtain
\begin{align}
 v_\mu(\G^{-1})^{\mu\nu}v_\nu
 &=\tr X-\lambda\bigl[w_\mu w^\mu+(\tr X)^2\bigr]+\mathcal O(\lambda^2) \,.
 \label{eq:app-null-expansion}
\end{align}
For $\tr X=0$, \eqref{eq:app-null-expansion} and $\mathcal K^2=1+\mathcal O(\lambda)$
give $\mathcal K C=-\lambda w_\mu w^\mu$ to first order. By
\eqref{eq:app-null-det}, this equality is exact
on the entire branch. Dividing by $\mathcal K$ yields \eqref{eq:null-C-fields}.

\section{Perturbative uniqueness of the DBI solution}
\label{app:uniqueness}

In this appendix, we investigate whether the flow equations
derived in the main text uniquely determine the DBI Lagrangian
starting from Maxwell theory and free massless scalars
at $\lambda=0$.
We consider formal power series in $\lambda$ with smooth,
covariant coefficients depending only on $g_{\mu\nu}$,
$F_{\mu\nu}$ and $v_\mu^I\equiv\partial_\mu\phi^I$.
For each candidate Lagrangian, we compute the stress tensor
from \eqref{eq:stress-definition}.

\subsection{The flow in terms of the stress tensor alone}
\label{app:uniqueness-stress}

We first consider the flow equations \eqref{eq:main-flow}
and \eqref{eq:null-T} for a single scalar in four dimensions.
Since the Maxwell stress tensor is traceless in four dimensions,
we have $\tr T_0=-\tr X$.
The denominator in the last line of \eqref{eq:main-flow}
is therefore $-2\tr X+\mathcal O(\lambda)$.

\medskip

Suppose that two solutions, say $\Lag_\lambda^{(1)}$ and $\Lag_\lambda^{(2)}$ with the same free limit
first differ at order $\lambda^n$, with $n\geq1$,
and denote the difference of their coefficients by $f$:
\begin{align}
    \mathcal{L}^{(1)}_\lambda - \mathcal{L}^{(2)}_\lambda &= \lambda^n f + \mathcal{O}(\lambda^{n+1}).
\end{align}
Differentiating the difference of the two Lagrangians
with respect to $\lambda$, we obtain
\begin{align}
 \frac{\partial\Lag_\lambda^{(1)}}{\partial\lambda}
 -\frac{\partial\Lag_\lambda^{(2)}}{\partial\lambda}
 &=n\lambda^{n-1}f+\mathcal O(\lambda^n) \,.
\end{align}
On the other hand, by \eqref{eq:stress-definition},
the two stress tensors agree through order $\lambda^{n-1}$.
Since both the numerator and the denominator in the last
line of \eqref{eq:main-flow} are polynomials in $\lambda$
and the components of the stress tensor, they also agree
through the same order.

\medskip

For $\tr X\ne0$, the denominator has a nonzero constant
term, so the right-hand sides of the two flow equations
agree through order $\lambda^{n-1}$.
Subtracting \eqref{eq:main-flow} for $\Lag_\lambda^{(2)}$
from that for $\Lag_\lambda^{(1)}$, we therefore find
\begin{align}
 \frac{\partial\Lag_\lambda^{(1)}}{\partial\lambda}
 -\frac{\partial\Lag_\lambda^{(2)}}{\partial\lambda}
 &=\mathcal O(\lambda^n) \,.
\end{align}
Comparing the coefficients of $\lambda^{n-1}$
in the two expressions above, we obtain
\begin{align}
 nf&=0 \,.
\end{align}
Hence $f$ vanishes for $\tr X\ne0$ and, by continuity,
also for $\tr X=0$.
Since the DBI Lagrangian satisfies both
\eqref{eq:main-flow} and \eqref{eq:null-T},
it is the unique formal power series solution
with the prescribed free limit.

\subsection{The flow with shift currents}
\label{app:uniqueness-current}

We now turn to the flow equation
\eqref{eq:multiscalar-general-flow} for $N$ scalars
in arbitrary dimension $d\geq2$.
Owing to the explicit factor of $1/\lambda$ on its
right-hand side, the argument of
Appendix~\ref{app:uniqueness-stress} no longer applies
directly.
Here we additionally require that, for constant scalars,
the Lagrangian reduce to the BI Lagrangian to all orders
in $\lambda$.

\medskip

For each candidate Lagrangian, we use
\begin{align}
 J_I^\mu&=\frac{\partial\Lag_\lambda}{\partial v_\mu^I} \,,
 \qquad
 \Pi^{\mu\nu}=g^{\mu\nu}-\lambda T^{\mu\nu} \,,
 \qquad
 C=\sum_{I=1}^N J_I^\mu(\Pi^{-1})_{\mu\nu}J_I^\nu \,.
\end{align}

\medskip

Assume that $\lambda$ is the only dimensionful parameter.
Since $[F_{\mu\nu}]=[v_\mu^I]=d/2$ and $[\lambda]=-d$,
dimensional analysis gives
\begin{align}
 \Lag_{s^2\lambda}(s g_{\mu\nu},F_{\mu\nu},s^{-1/2}v_\mu^I)
 &=s^{-2}\Lag_\lambda(g_{\mu\nu},F_{\mu\nu},v_\mu^I) \,.
\end{align}
Indeed, the components of both $F_{\mu\nu}$ and $v_\mu^I$ in an
orthonormal frame scale as $s^{-1}$.
Differentiating at $s=1$ and using \eqref{eq:stress-definition}, we obtain
\begin{align}
 \frac{\partial\Lag_\lambda}{\partial\lambda}
 &=\frac{1}{4\lambda}\left(
 (d-4)\Lag_\lambda-\tr T+\sum_{I=1}^N v_\mu^I J_I^\mu
 \right)
  \,.
\end{align}
Comparing with \eqref{eq:multiscalar-general-flow},
\begin{align*}
     \frac{\partial\Lag_\lambda}{\partial\lambda}
 &=-\frac{1}{4\lambda}
 \left[(4-d)\Lag_\lambda+\tr T+C\right] \,,
\end{align*}
we find
\begin{align}
 \sum_{I=1}^N J_I^\mu
 \left[v_\mu^I+(\Pi^{-1})_{\mu\nu}J_I^\nu\right]&=0 \,.
 \label{eq:uniqueness-current}
\end{align}

\medskip

Suppose that two solutions $\Lag_\lambda^{(1)}$ and
$\Lag_\lambda^{(2)}$ of the flow equation
\eqref{eq:multiscalar-general-flow} with the same free limit
and the same BI boundary condition first differ at order
$\lambda^n$, with $n\geq1$.
As in Appendix~\ref{app:uniqueness-stress}, we denote the
difference of their coefficients at this order by $f$ and write
\begin{align}
 \Lag_\lambda^{(1)}-\Lag_\lambda^{(2)}
 &=\lambda^n f+\mathcal O(\lambda^{n+1}) \,.
\end{align}
By the definition of the shift currents, we then have
\begin{align}
 \Delta J_I^\mu &\equiv J_I^{(1)\mu}-J_I^{(2)\mu}
 =\lambda^n\frac{\partial f}{\partial v_\mu^I}
 +\mathcal O(\lambda^{n+1}) \,.
\end{align}
On the other hand, by \eqref{eq:stress-definition},
the two stress tensors agree through order $\lambda^{n-1}$.
Since $\Pi^{\mu\nu}=g^{\mu\nu}-\lambda T^{\mu\nu}$,
both $\Pi^{\mu\nu}$ and $(\Pi^{-1})_{\mu\nu}$
agree through order $\lambda^n$.

\medskip

We now write \eqref{eq:uniqueness-current} for each of the
two solutions. Denoting by $C^{(a)}$ the contraction of the
shift currents computed from $\Lag_\lambda^{(a)}$ ($a=1,2$),
we have
\begin{align}
 \sum_{I=1}^N v_\mu^I J_I^{(1)\mu}+C^{(1)} &=0 \,,\\
 \sum_{I=1}^N v_\mu^I J_I^{(2)\mu}+C^{(2)} &=0 \,.
\end{align}
Subtracting the second equation from the first, we obtain
\begin{align}
 \sum_{I=1}^N v_\mu^I\Delta J_I^\mu
 +C^{(1)}-C^{(2)}&=0 \,.
 \label{eq:uniqueness-current-difference}
\end{align}

\medskip

To evaluate $C^{(1)}-C^{(2)}$ through order $\lambda^n$,
we may use the same $(\Pi^{-1})_{\mu\nu}$ in both contractions,
since the two inverse tensors agree up to this order.
Using the symmetry of $(\Pi^{-1})_{\mu\nu}$, we find
\begin{align}
 C^{(1)}-C^{(2)}
 &=\sum_{I=1}^N(\Pi^{-1})_{\mu\nu}
 \left(
 J_I^{(1)\mu}J_I^{(1)\nu}
 -J_I^{(2)\mu}J_I^{(2)\nu}
 \right)
 +\mathcal O(\lambda^{n+1})
 \notag\\
 &=\sum_{I=1}^N\Delta J_I^\mu
 (\Pi^{-1})_{\mu\nu}
 \left(J_I^{(1)\nu}+J_I^{(2)\nu}\right)
 +\mathcal O(\lambda^{n+1}) \,.
\end{align}
Since $\Delta J_I^\mu$ is of order $\lambda^n$,
only the zeroth-order term of the factor multiplying
$\Delta J_I^\mu$ contributes at this order.
At $\lambda=0$, both solutions give
$J_I^\mu=-g^{\mu\nu}v_\nu^I$ and
$(\Pi^{-1})_{\mu\nu}=g_{\mu\nu}$.
Hence
\begin{align}
\left.
 (\Pi^{-1})_{\mu\nu}
 \left(J_I^{(1)\nu}+J_I^{(2)\nu}\right) 
 \right|_{\lambda=0}
 &=-2v_\mu^I+\mathcal O(\lambda) \,,
\end{align}
and consequently
\begin{align}
 C^{(1)}-C^{(2)}
 &=-2\sum_{I=1}^N v_\mu^I\Delta J_I^\mu
 +\mathcal O(\lambda^{n+1})
 \notag\\
 &=-2\lambda^n\sum_{I=1}^N
 v_\mu^I\frac{\partial f}{\partial v_\mu^I}
 +\mathcal O(\lambda^{n+1}) \,.
\end{align}
Substituting this expression into
\eqref{eq:uniqueness-current-difference}
and comparing the coefficients of $\lambda^n$, we obtain
\begin{align}
 \sum_{I=1}^N v_\mu^I
 \frac{\partial f}{\partial v_\mu^I}&=0 \,.
\end{align}

\medskip

To apply the BI boundary condition, we scale all the scalar
gradients to zero while keeping $g_{\mu\nu}$ and $F_{\mu\nu}$ fixed.
Writing $v$ for the collection of gradients $v_\mu^I$, we evaluate
the preceding equation at $tv$ and use the chain rule to obtain
\begin{align}
 t\frac{\dd}{\dd t}f(tv)
 &=\sum_{I=1}^N t v_\mu^I
 \frac{\partial f}{\partial v_\mu^I}(tv)
 =0 \qquad (0<t\leq1) \,.
\end{align}
Thus $f(tv)$ is constant in $t$ on this interval.
By continuity at $v=0$, we have
\begin{align}
 f(v)&=\lim_{t\to0^+}f(tv)=f(0) \,.
\end{align}
At $v=0$, both solutions reduce to the BI Lagrangian, so their
coefficients of $\lambda^n$ agree and $f(0)=0$.
Hence $f$ vanishes for all $v$, contradicting the assumption
that the two solutions first differ at order $\lambda^n$.
The DBI Lagrangian is therefore the unique solution of
\eqref{eq:multiscalar-general-flow} as a formal power series
in $\lambda$ under the stated assumptions.



\begin{thebibliography}{10}

\bibitem{Sorokin2021}
D.P.~Sorokin, \emph{{Introductory Notes on Non-linear Electrodynamics and its
  Applications}}, \href{https://doi.org/10.1002/prop.202200092}{\emph{Fortsch.
  Phys.} {\bfseries 70} (2022) 2200092}
  [\href{https://arxiv.org/abs/2112.12118}{{\ttfamily 2112.12118}}].

\bibitem{BornInfeld1934}
M.~Born and L.~Infeld, \emph{{Foundations of the new field theory}},
  \href{https://doi.org/10.1098/rspa.1934.0059}{\emph{Proc. Roy. Soc. Lond. A}
  {\bfseries 144} (1934) 425}.

\bibitem{Bandos2020}
I.~Bandos, K.~Lechner, D.~Sorokin and P.K.~Townsend, \emph{{A non-linear
  duality-invariant conformal extension of Maxwell's equations}},
  \href{https://doi.org/10.1103/PhysRevD.102.121703}{\emph{Phys. Rev. D}
  {\bfseries 102} (2020) 121703}
  [\href{https://arxiv.org/abs/2007.09092}{{\ttfamily 2007.09092}}].

\bibitem{Ferko2023Duality}
C.~Ferko, S.M.~Kuzenko, L.~Smith and G.~Tartaglino-Mazzucchelli,
  \emph{{Duality-invariant nonlinear electrodynamics and stress tensor flows}},
  \href{https://doi.org/10.1103/PhysRevD.108.106021}{\emph{Phys. Rev. D}
  {\bfseries 108} (2023) 106021}
  [\href{https://arxiv.org/abs/2309.04253}{{\ttfamily 2309.04253}}].

\bibitem{Ferko2023Birefringence}
C.~Ferko, L.~Smith and G.~Tartaglino-Mazzucchelli, \emph{{Stress Tensor flows,
  birefringence in non-linear electrodynamics and supersymmetry}},
  \href{https://doi.org/10.21468/SciPostPhys.15.5.198}{\emph{SciPost Phys.}
  {\bfseries 15} (2023) 198}
  [\href{https://arxiv.org/abs/2301.10411}{{\ttfamily 2301.10411}}].

\bibitem{RussoTownsend2023}
J.G.~Russo and P.K.~Townsend, \emph{{Nonlinear electrodynamics without
  birefringence}}, \href{https://doi.org/10.1007/JHEP01(2023)039}{\emph{JHEP}
  {\bfseries 01} (2023) 039}
  [\href{https://arxiv.org/abs/2211.10689}{{\ttfamily 2211.10689}}].

\bibitem{SmirnovZamolodchikov2016}
F.A.~Smirnov and A.B.~Zamolodchikov, \emph{{On space of integrable quantum
  field theories}},
  \href{https://doi.org/10.1016/j.nuclphysb.2016.12.014}{\emph{Nucl. Phys. B}
  {\bfseries 915} (2017) 363}
  [\href{https://arxiv.org/abs/1608.05499}{{\ttfamily 1608.05499}}].

\bibitem{Cavaglia:2016oda}
A.~Cavagli{\`a}, S.~Negro, I.M.~Sz{\'e}cs{\'e}nyi and R.~Tateo, \emph{{$T
  \bar{T}$-deformed 2D Quantum Field Theories}},
  \href{https://doi.org/10.1007/JHEP10(2016)112}{\emph{JHEP} {\bfseries 10}
  (2016) 112} [\href{https://arxiv.org/abs/1608.05534}{{\ttfamily
  1608.05534}}].

\bibitem{Conti2018}
R.~Conti, L.~Iannella, S.~Negro and R.~Tateo, \emph{{Generalised Born-Infeld
  models, Lax operators and the $T\bar{T}$ perturbation}},
  \href{https://doi.org/10.1007/JHEP11(2018)007}{\emph{JHEP} {\bfseries 11}
  (2018) 007} [\href{https://arxiv.org/abs/1806.11515}{{\ttfamily
  1806.11515}}].

\bibitem{Taylor2018}
M.~Taylor, \emph{{$T \bar{T}$ deformations in general dimensions}},
  \href{https://doi.org/10.4310/ATMP.2023.v27.n1.a2}{\emph{Adv. Theor. Math.
  Phys.} {\bfseries 27} (2023) 37}
  [\href{https://arxiv.org/abs/1805.10287}{{\ttfamily 1805.10287}}].

\bibitem{Babaei2022}
H.~Babaei-Aghbolagh, K.~Babaei~Velni, D.M.~Yekta and H.~Mohammadzadeh,
  \emph{{Emergence of non-linear electrodynamic theories from
  $T\overline{T}$-like deformations}},
  \href{https://doi.org/10.1016/j.physletb.2022.137079}{\emph{Phys. Lett. B}
  {\bfseries 829} (2022) 137079}
  [\href{https://arxiv.org/abs/2202.11156}{{\ttfamily 2202.11156}}].

\bibitem{Ferko2022}
C.~Ferko, L.~Smith and G.~Tartaglino-Mazzucchelli, \emph{{On Current-Squared
  Flows and ModMax Theories}},
  \href{https://doi.org/10.21468/SciPostPhys.13.2.012}{\emph{SciPost Phys.}
  {\bfseries 13} (2022) 012}
  [\href{https://arxiv.org/abs/2203.01085}{{\ttfamily 2203.01085}}].

\bibitem{Conti2022}
R.~Conti, J.~Romano and R.~Tateo, \emph{{Metric approach to a $
  \mathrm{T}\overline{\mathrm{T}} $-like deformation in arbitrary dimensions}},
  \href{https://doi.org/10.1007/JHEP09(2022)085}{\emph{JHEP} {\bfseries 09}
  (2022) 085} [\href{https://arxiv.org/abs/2206.03415}{{\ttfamily
  2206.03415}}].

\bibitem{Brizio2026}
N.~Brizio, M.~Kade, A.~Sfondrini and D.P.~Sorokin, \emph{{More on $
  T\overline{T} $-like deformations in higher dimensions}},
  \href{https://doi.org/10.1007/JHEP06(2026)262}{\emph{JHEP} {\bfseries 06}
  (2026) 262} [\href{https://arxiv.org/abs/2602.24058}{{\ttfamily
  2602.24058}}].

\bibitem{Pezhman2026}
Z.~Pezhman, H.~Babaei-Aghbolagh and K.~Babaei~Velni, \emph{{Exact
  $T\bar{T}$-Like Flows in Nonlinear Electrodynamics}},
  \href{https://arxiv.org/abs/2610.23281}{{\ttfamily 2610.23281}}.

\bibitem{Blair2025}
C.D.A.~Blair, J.~Lahnsteiner, N.A.~Obers and Z.~Yan, \emph{{Matrix theory
  reloaded: a BPS road to holography}},
  \href{https://doi.org/10.1007/JHEP02(2025)024}{\emph{JHEP} {\bfseries 02}
  (2025) 024} [\href{https://arxiv.org/abs/2410.03591}{{\ttfamily
  2410.03591}}].

\bibitem{Ferko2024DBI}
C.~Ferko, Y.~Hu, Z.~Huang, K.~Koutrolikos and G.~Tartaglino-Mazzucchelli,
  \emph{{$T \overline{T}$-like flows and $3d$ nonlinear supersymmetry}},
  \href{https://doi.org/10.21468/SciPostPhys.16.1.038}{\emph{SciPost Phys.}
  {\bfseries 16} (2024) 038}
  [\href{https://arxiv.org/abs/2302.10410}{{\ttfamily 2302.10410}}].

\bibitem{Tseytlin1999}
A.A.~Tseytlin, \emph{{Born-Infeld action, supersymmetry and string theory}},
  in \emph{{The Many Faces of the Superworld: Yuri Golfand Memorial Volume}},
  M.A.~Shifman, ed., pp.~417--452, World Scientific (2000),
  \href{https://doi.org/10.1142/9789812793850_0025}{DOI}
  [\href{https://arxiv.org/abs/hep-th/9908105}{{\ttfamily hep-th/9908105}}].

\bibitem{Bergshoeff2013}
E.~Bergshoeff, F.~Coomans, R.~Kallosh, C.S.~Shahbazi and A.~Van~Proeyen,
  \emph{{Dirac-Born-Infeld-Volkov-Akulov and Deformation of Supersymmetry}},
  \href{https://doi.org/10.1007/JHEP08(2013)100}{\emph{JHEP} {\bfseries 08}
  (2013) 100} [\href{https://arxiv.org/abs/1303.5662}{{\ttfamily 1303.5662}}].

\end{thebibliography}
\end{document}